\PassOptionsToPackage{table}{xcolor}
\documentclass[sigconf]{acmart}

\makeatletter
\renewcommand{\@fnsymbol}[1]{%
  \ensuremath{\ifcase#1\or\dagger\or\ddagger\or
  \mathsection\or\mathparagraph\or
  \|\or **\or\dagger\dagger\or
  \ddagger\ddagger\else\@ctrerr\fi}%
}
\makeatother

\AtBeginDocument{%
  }

\setcopyright{acmlicensed}
\copyrightyear{2027}
\acmYear{2027}
\acmDOI{XXXXXXX.XXXXXXX}

\acmConference[CHI '27]{Proceedings of the 2027 CHI Conference on Human Factors in Computing Systems}{May 10--14, 2027}{Pittsburgh, PA, USA}

\acmISBN{}

\acmSubmissionID{1772}

\usepackage{geometry}

\usepackage{multirow}
\usepackage{graphicx}
\usepackage{array}
\newcolumntype{C}[1]{>{\centering\arraybackslash}m{#1}}

\usepackage{tabularx}
\usepackage{booktabs}
\usepackage{hyperref}
\usepackage{subcaption}
\usepackage{arydshln} 
\usepackage{xcolor} 
\usepackage{hhline}
\usepackage{enumitem}
\usepackage{makecell}      
\usepackage{threeparttable} 

\definecolor{linkblue}{HTML}{3377FF}
\newcommand{\link}[1]{%
   \texttt{\textcolor{linkblue}{#1}}%
}

\begin{document}

\title{\textsc{PolicyProbe}: Using Robot Policies to Prioritize and Evaluate Explanations of Embodied Skill}

\author{Hyunyoung Han}
\authornote{Part of this work was conducted during a research visit to the University of Glasgow.}
\orcid{0009-0002-4681-5021}
\affiliation{%
  \institution{KAIST}
  \city{Daejeon}
  \country{Korea}
}
\email{hyhan@kaist.ac.kr}

\author{Jieyeon Woo}
\affiliation{%
  \institution{Korea Institute of Machinery \& Materials}
  \city{Daejeon}
  \country{Korea}
}

\author{Mingyu Han}
\affiliation{%
  \institution{KAIST}
  \city{Daejeon}
  \country{Korea}
}

\author{Ammar Al-Taie}
\affiliation{%
  \institution{WHOOP}
  \city{Doha}
  \country{Qatar}
}

\author{John Williamson}
\affiliation{%
  \institution{University of Glasgow}
  \city{Glasgow}
  \country{United Kingdom}
}

\author{Roderick Murray-Smith}
\affiliation{%
  \institution{University of Glasgow}
  \city{Glasgow}
  \country{United Kingdom}
}

\author{Ian Oakley}
\affiliation{%
  \institution{KAIST}
  \city{Daejeon}
  \country{Korea}
}
\email{ian.r.oakley@gmail.com}

\renewcommand{\shortauthors}{Han et al.}
\begin{abstract}
  Embodied skills often rely on control relations that performers enact but cannot readily articulate, making them hard to teach. Video demonstrations show skilled performance but not which of many cues are critical. We investigate how learned robot policies can support the identification of candidate control relations. In paddle--ball bouncing, six competent humanoid policies serve as instrumented probes: a common outcome-loading score ranks eight candidates alongside complementary control diagnostics. We examine 256 human-observer explanations and 192 VLM explanations crossing three information sources with structured and unstructured elicitation. Structured elicitation yields more complete explanations, whereas policy-derived information yields more observationally aligned VLM explanations in our fixed model panel, without increasing completeness. Some complete and aligned explanations also receive model-conditioned support under counterfactual intervention. Calibration and sensitivity analyses characterize the physical model's uncertainty. Our work treats embodied-skill explanation as a two-stage process: identifying and validating candidate relations, then determining how to communicate them.

\end{abstract}

\ccsdesc[500]{Human-centered computing~Human computer interaction (HCI)}
\ccsdesc[300]{Human-centered computing~Interaction design theory, concepts and paradigms}
\ccsdesc[100]{Computing methodologies~Reinforcement learning}

\keywords{embodied skill, explanation evaluation, candidate control relations, observational grounding, reinforcement learning}

\begin{teaserfigure}
  \includegraphics[width=\textwidth]{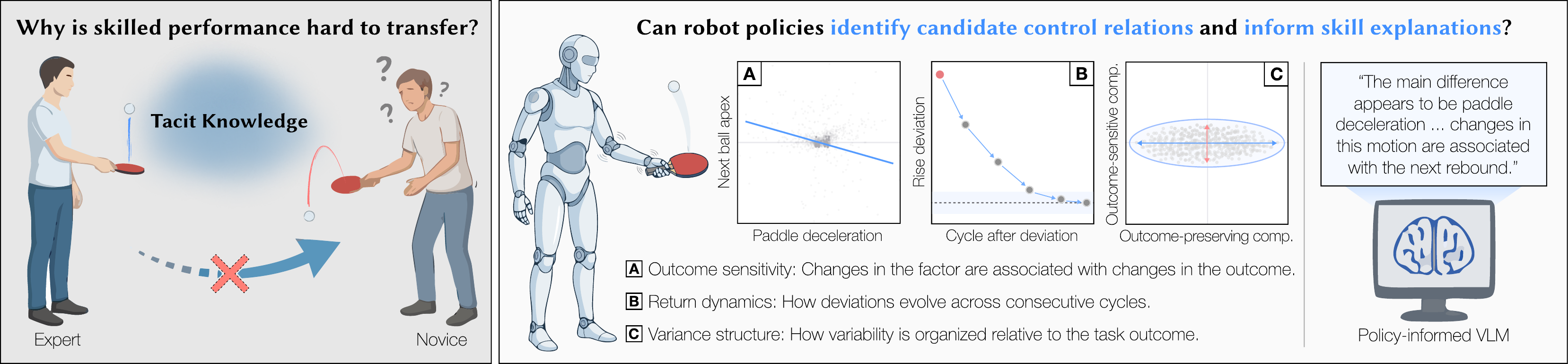}
  \caption{Skilled control can depend on relations that are easier to enact than to articulate. We use learned robot policies to identify and prioritize candidate control relations. Human observers and VLMs articulate explanations of contrasting performances, which we test for structural completeness, observational grounding, and counterfactual intervention. Together, this pipeline uses robot learning to make candidate explanations articulable and empirically testable.}
  \Description{An expert and novice illustrate the difficulty of transferring embodied skill; learned policies provide candidate task factors, followed by explanation elicitation and three stages of evaluation.}
  \label{fig:teaser}
\end{teaserfigure}


\maketitle

\section{Introduction}
Much of what people know how to do, they cannot fully explain. A cyclist can regain balance after hitting a bump without consciously specifying each correction, and a juggler can coordinate a fluid sequence of throws and catches without articulating the timing of every movement. Yet, when asked how they succeed, skilled performers may offer only coarse advice such as ``keep your balance'' or ``feel the rhythm.'' The fine-grained perceptual and bodily adjustments that sustain their performance are reliably enacted but remain difficult to articulate. This gap between what people can do and what they can explain is a hallmark of \emph{tacit knowledge}: we know more than we can tell~\cite{polanyi1966tacit}. Tacit knowledge is particularly evident in embodied skills, where bodily know-how can resist explicit description~\cite{collins2010tacit} and successful performance depends on the continuous coordination of perception and action~\cite{bernstein1967coordination}. Even when experts can demonstrate a skill, the cues they rely on typically remain difficult to verbalize~\cite{masters1992knowledge, beilock2001fragility, flegal2008overthinking}. In this way, tacitness represents a practical problem that must be addressed when a skill is taught, diagnosed, or scaffolded: a performer may execute successfully without being able to identify the perceptual--motor variables that another person should attend to or correct.

This problem also arises in Human-Computer Interaction~(HCI). While many systems aim to support embodied learning through techniques such as demonstration~\cite{perrault2020pose}, overlay~\cite{anderson2013youmove}, and real-time feedback~\cite{sigrist2013augmented, nishida2022digitusync}, their instructional value depends on selecting a property that matters to the task. This is a fundamental problem, as any complex motion contains both consequential qualities and harmless variations~\cite{scholz1999uncontrolled, latash2002motor, todorov2002optimal}; presenting both with equal emphasis can direct a learner toward the wrong property. Techniques for extracting salient relationships typically rely on expert reports via verbal protocols. However, verbal reports provide limited access to the processes underlying skilled behavior~\cite{nisbett1977telling}, particularly once performance has become proceduralized~\cite{beilock2001fragility}; moreover, explicitly attending to or verbalizing components of a proceduralized skill can itself degrade performance~\cite{masters1992knowledge, beilock2001fragility, flegal2008overthinking}. While structured variants such as Cognitive Task Analysis~(CTA) address these limitations by grounding elicitation in concrete incidents, timelines, and counterfactual probes~\cite{klein1989critical, hoffman1998critical, crandall2006working}, instrumented execution can complement these qualitative accounts by testing whether a named variable is associated with task outcome rather than merely salient in memory or plausible in hindsight. 

We explore an additional source of evidence: humanoid robot policies whose observations, actions, and outcomes can be inspected across repeated performance. We refer to this use of a policy as an \emph{instrumented probe}. The approach is simple: a controller is trained to repeatedly and successfully perform an embodied task, allowing researchers to measure how candidate variables vary and relate to outcomes. Reinforcement learning~\cite{sutton2018reinforcement} provides the controller. After training, a common standardized outcome-loading score compares a set of domain-informed candidates within each policy. We also analyze task-structured variability, and we estimate feedback and cycle-to-cycle return dynamics as complementary diagnostics~\cite{scholz1999uncontrolled, muller2004decomposition, todorov2002optimal}. We apply this idea to a paddle--ball bouncing task. Each ball impact initiates a measurable cycle, performance yields repeated within-policy observations, and ball trajectory errors fluctuate across cycles. Prior research has connected ball impact velocity and acceleration to stable rhythmic bouncing, providing theory-derived policy candidates~\cite{schaal1996one, sternad2001bouncing, dijkstra2004dialogue, wei2007passive, siegler2010passive}. This task also creates a useful HCI contrast: paddle orientation is relatively stable and visually conspicuous, whereas impact velocity and deceleration are fleeting. In this way, candidate control relationships may be more or less observable. 

The central question is whether robot policy traces can provide a task-grounded reference for identifying and evaluating explanations of embodied skill. We separate the problem into two stages. First, six independently learned policies prioritize candidate relations, with sensitivity to the metric, cutoff and sampled episodes made explicit. Second, human observers and VLMs explain the same pairs of contrasting human performances under the same two elicitation formats: unstructured, in their own words, or structured, with the roles of an explanation made explicit. For VLMs, each format is further crossed with three sources of task information: the performances alone, relations prioritized by the policies, or relations from published motor-control research. The two informed packages share candidate definitions and presentation, so the comparison concerns what each source contributes to explanation quality.

We evaluate explanations in three stages, following what an explanation must do to guide a learner: be specific enough to test, be true of the performance, and concern a difference that bears on the outcome. Structural completeness asks whether an explanation states a coherent factor, comparative direction, temporal anchor and outcome relation. Because a complete explanation can misdescribe the performance, observational accuracy checks whether the claimed difference is present at the event or interval it names. Because an observed difference can be incidental, counterfactual intervention asks whether changing that factor in a physical model of the event changes its modeled consequence in the predicted direction. These checks evaluate articulated relations, not the knowledge held by the source performers. We call this pipeline, from policy-based prioritization of candidate relations through the three evaluation stages, P\textsc{olicy}P\textsc{robe}.

Our results yield three principal findings. First, independently trained policies consistently prioritize fleeting impact-related quantities, most stably paddle deceleration, over the visually conspicuous paddle orientation, although not every prioritized candidate is equally robust to sampling and training choices. Second, structured elicitation yields more complete accounts, whereas policy information is associated with more observationally aligned VLM explanations in our fixed model panel, without increasing completeness. Some of these explanations also receive model-conditioned interventional support. Third, articulating a relation and identifying a relation supported by the task are separable problems. Skill-support systems can scaffold the former, while execution evidence can inform the latter.

These findings suggest a broader role for learned policies as \emph{epistemic tools}: systems through which hypotheses about skilled control can be logged, compared and tested. A policy need not reproduce human cognition to inform what an interactive system should explain. Execution evidence can first prioritize candidate cues, accounts can articulate their proposed roles in human performance, and observation and intervention can test the resulting claims before a cue is communicated to a learner.

This paper makes three contributions.
\begin{itemize}[leftmargin=.5cm]
\item \textbf{Robot policies as execution-based evidence for prioritizing candidate control relations.} We rank candidate relations by their association with task outcome in the executions of independently trained policies, and agreement across policies indicates which priorities are stable. This gives explanation and skill-support systems a basis other than visual salience for deciding which relations to address.
\item \textbf{P\textsc{olicy}P\textsc{robe}, a pipeline for evaluating explanations of embodied skill.} It tests whether an explanation is complete, observed in the recorded performance, and consequential under intervention, for explanations from people and VLMs alike.
\item \textbf{Evidence that a complete explanation is not necessarily a grounded one.} Structure makes explanations more complete but not human explanations more accurate, whereas task information, most clearly from policies, is associated with better-grounded VLM explanations.
\end{itemize}
\section{Background and Related Work}
\label{sec:related-work}

\subsection{Tacit Control Knowledge in Embodied Skill}
Tacit knowledge is \textit{``knowledge that is expressed through competent action but not fully available as explicit description''}~\cite{polanyi1966tacit, nonaka1994dynamic}. The lack of available explicit description is a limitation that is especially consequential for embodied tasks such as running, cycling, or other sports, as well as skilled manual labor, such as factory work. In such tasks, successful performance emerges from continuous coordination among perception, movement, timing, and task dynamics rather than from rules that can be specified in advance~\cite{bernstein1967coordination}. A skilled performer may therefore perceive and respond to a task-relevant change without being able to articulate which variable mattered, when it became consequential, or how it guided corrective action.

Verbal-report and expert-elicitation methods can reveal the goals, strategies, and decision cues that underlie performance when these are accessible to introspection~\cite{ericsson1980verbal, ericsson1993protocol}. Structured approaches such as the Critical Decision Method~\cite{klein1989critical, hoffman1998critical} and Cognitive Task Analysis~\cite{crandall2006working} further ground elicitation in concrete incidents, timelines, expectations, and alternatives, helping experts recover cues that may be omitted from general accounts. However, people may have little or no direct introspective access to the processes underlying their judgments and behavior, yet still provide plausible explanations based on implicit causal theories~\cite{nisbett1977telling}. Motor-learning research further shows that skilled control tends to become less dependent on explicit rules and may even be disrupted when performers direct attention back toward proceduralized processes~\cite{masters1992knowledge, beilock2001fragility, flegal2008overthinking}. Expert explanations are therefore valuable but incomplete evidence about the control processes underlying skilled performance.

Tacit control knowledge remains a motivation rather than a measured outcome here. Functional relevance of a relation is insufficient to establish that a human performer knows or uses it tacitly. We study candidate control relations and observers' explanations, reserving claims about performers' own knowledge for studies that directly examine their control and self-explanation.

\subsection{Externalizing and Evaluating Skill Explanations}
HCI and motor-learning systems support embodied learning through techniques such as demonstrations, movement comparisons, alternative visualizations, and multimodal feedback~\cite{sigrist2013augmented}. For example, YouMove~\cite{anderson2013youmove} uses an augmented-reality mirror to overlay recorded demonstrations on the learner's reflection, while MoveOn~\cite{riviere2019capturing} supports the decomposition and representation of movement for teaching and learning. LightGuide~\cite{sodhi2012lightguide} projects movement guidance directly onto the user's body, and Physio@Home~\cite{tang2015physioathome} provides real-time visual guidance on clinically selected movement features. In the area of exercise and balance training, GymSoles++~\cite{elvitigala2021gymsoles} externalizes center-of-pressure information, whereas MTBalance~\cite{berentsen2021mtbalance} provides feedback on posture during mountain biking. What this work shares is its focus on delivering cues defined in advance (e.g., from theory~\cite{krasnow2015motor, guss2016attentional} or practice~\cite{han2026make, xu2026weldar}) and believed to support learning. 
This body of work thus primarily addresses a \emph{cue-delivery} problem: given a feature believed to matter, how should it be represented so that a learner can understand and act on it? 

We address the preceding \emph{cue-prioritization} problem: before an instructional cue can be delivered, there must be some basis for determining which aspects of performance warrant attention. Prior work provides several ways to produce candidate explanations of embodied skill. \textbf{Human explanations} can draw on performers' experience or observers' interpretations of visible performance. Verbal reports and structured elicitation have been used to surface goals, strategies, and task cues that may otherwise remain implicit~\cite{ericsson1980verbal, crandall2006working}. However, such accounts remain constrained by introspective access and may privilege features that are salient or plausible without establishing their functional role in control~\cite{nisbett1977telling}. \textbf{Vision--language models} provide another route from observed performance to explicit description. Contemporary VLMs can translate visual--temporal observations into natural-language accounts of actions and events~\cite{lin2024videollava}. Yet descriptive competence does not necessarily imply sensitivity to the physical or dynamical relations that determine task outcome, and recent evaluations continue to identify limitations in VLMs' physical reasoning~\cite{chow2025physbench}. Their outputs can therefore provide candidate interpretations of performance, but not by themselves evidence that an articulated feature matters for successful control.

This distinction parallels work in explainable AI that separates explanations that appear plausible to people from those that faithfully reflect the process responsible for an outcome~\cite{jacovi2020faithfulness, hase2020evaluating, deyoung2020eraser}. It is particularly consequential for embodied skill: a conspicuous movement feature may be easy to describe yet have little effect on task success, whereas a recurrent, but fleeting, perceptual-motor relation may be easy to miss but critical for performance. In this way, we identify both human elicitation and VLM-based interpretation as parallel mechanisms for generating candidate explanations describing strategies for physical task performance. In our study, both sources provide candidate explanations whose correctness requires an additional check against execution evidence.

\subsection{Learned Controllers as Instruments for Studying Skilled Control}
Motor control research characterizes skill as selective stabilization rather than exact reproduction of movement. Optimal feedback control theory proposes that controllers correct deviations that threaten task success while tolerating variation in task-irrelevant directions~\cite{todorov2002optimal}. The uncontrolled-manifold approach operationalizes this idea by separating variability that changes a task-level result from variability that preserves it~\cite{scholz1999uncontrolled, latash2002motor}, and related work decomposes goal-directed performance into tolerance, noise, and covariation~\cite{muller2004decomposition}. Paddle--ball bouncing has served as a model task for this view because it combines rhythmic movement with discrete impacts~\cite{ronsse2010optimal, ronsse2010bouncingBetween}. \citeauthor{sternad2001bouncing}~\cite{sternad2001bouncing} showed that performers strike the ball while the paddle decelerates, a strategy that confers passive stability, and later studies showed that performers combine this passive stability with active control~\cite{deRugy2003PassiveStability, wei2007passive}, depending in part on available visual information~\cite{siegler2010passive}. These analyses, however, require researchers to choose the task and movement variables in advance, and their conclusions depend on that choice~\cite{sternad2010coordinate}.

Learned controllers offer a complementary way to study skilled behavior. Computational rationality explains behavior as a bounded-optimal adaptation to the constraints of an agent's body, cognition, and environment~\cite{lewis2014computational}, and HCI research increasingly implements this idea with reinforcement learning~\cite{oulasvirta2022computational}. For example, \citeauthor{fischer2021reinforcement}~\cite{fischer2021reinforcement} trained a policy to control a biomechanical model of the human arm and found that it reproduced regularities of human pointing, including Fitts' Law. In robotics, deep reinforcement learning acquires dynamic motor skills in simulation~\cite{peng2018deepmimic, rudin2022learning}, yielding controllers whose observations, actions, and outcomes can be fully logged. Such work models human behavior or builds robot skills, but does not identify which task relations a learner should attend to.

Interpreting what a learned policy depends on is itself difficult. Deep reinforcement learning outcomes vary substantially across random seeds and implementation choices~\cite{henderson2018deep, agarwal2021deep}, so a pattern found in one policy may not hold for another trained on the same task. Explanations of learned agents can also mislead. \citeauthor{atrey2020exploratory}~\cite{atrey2020exploratory} used counterfactual analysis to show that saliency maps often fail to reflect what deep reinforcement learning agents actually rely on, and \citeauthor{madumal2020explainable}~\cite{madumal2020explainable} instead explained agent behavior through causal models. Together, these findings suggest two requirements for using policies as a reference for embodied skill: candidate relations should replicate across independently trained policies, and claims derived from them should be tested rather than assumed. We apply the first requirement to policy analysis in \S\ref{sec:robot-probe} and the second to externalizations in \S\ref{sec:externalization} to \ref{sec:validation}.

\subsection{Summary and Research Questions}
This work builds on three foundations. First, embodied skill can depend on control relations that performers enact reliably without being able to fully articulate them. Second, existing learning systems provide effective ways to represent and deliver instructional cues, but generally assume that the relevant cue has already been identified. Third, motor-control theory motivates distinct questions about outcome association, task-structured variability and correction following deviation. Together, these perspectives motivate robot policy traces as an additional source of candidate task relations to be evaluated against human performance. We ask the following research questions~(RQs): 

\begin{itemize}[leftmargin=.5cm]
  \item \textbf{RQ1: Candidate identification.} Which domain-informed variables are prioritized by common analysis standards across independently learned robot policies?
  \item \textbf{RQ2: Explanation and validation.} How do explanation completeness, observational accuracy, and model-conditioned intervention support vary with elicitation format and the supplied source of task information?
\end{itemize}

\section{Learning and Probing Paddle--Ball Control with a Humanoid Robot}
\label{sec:robot-probe}
To answer \textbf{RQ1}, we ask which of eight domain-informed variables are consistently associated with the next ball apex across six competent policies. We rank all eight by the same outcome-loading statistic within each policy. Three additional measurements address different questions about execution: where variability lies, how action covaries with sensed state, and how the system returns across cycles. We report these measurements alongside the ranking wherever they are interpretable.

\subsection{Policy Learning and Probe Setup}
\label{subsec:probe-task}
\label{subsec:policy-learning}
\label{subsec:policy-qualification}
\textbf{Task and cycle definition.}
Paddle--ball bouncing provides repeated, event-bounded instances of the same control problem: each impact initiates a new ball-flight cycle with a measurable apex and next contact~\cite{sternad2001bouncing,ronsse2010optimal}. This repeated structure lets us observe how a competent controller handles the same task relation over many cycles without requiring identical paddle trajectories. Prior work on rhythmic bouncing motivates impact timing, paddle velocity and acceleration, and contact geometry as plausible task variables~\cite{schaal1996one, sternad2001bouncing, deRugy2003PassiveStability, wei2007passive}.

We implement the task with a 29-DoF Unitree G1 humanoid\footnote{\url{https://www.unitree.com/g1}}, chosen for its human-scale arm, in Isaac Sim\footnote{\url{https://developer.nvidia.com/isaac/sim}}. We train only the right arm to sustain in-place bouncing, because the task is arm-dominant and whole-body control would confound paddle control with balance. A 50-Hz policy issues residual joint-position targets to shoulder pitch, roll, and yaw, and to the elbow; the remaining joints, including the wrist, are held near a default pose, and the paddle is rigidly attached to the right palm. For cycle $k$, let $F_k$ denote the free-flight interval and $t_k^{\mathrm{sep}}$ the separation time. We use
\begin{equation}
\begin{aligned}
    A_k = \max_{t\in F_k} z_{\mathrm{ball}}(t), \quad
    R_k = A_k-z_{\mathrm{ball}}\!\left(t_k^{\mathrm{sep}}\right),
\end{aligned}
\label{eq:cycle-outcomes}
\end{equation}
where $A_k$ is the absolute apex and $R_k$ is the rise from separation to apex. $A_k$ is used when relating impact variables to the realized vertical outcome; $R_k$ is used for cycle-to-cycle return dynamics. This distinction prevents impacts at different separation heights from being treated as equivalent merely because they reach the same world-frame apex. Simulator settings, actuation, contact parameters, and event thresholds are reported in Appendix~\ref{app:implementation} and Appendix~\ref{app:qualification}.

\textbf{Policy learning.}
We train six policies with proximal policy optimization (PPO)~\cite{schulman2017ppo}. All optimize the same core bouncing objective, which rewards the intended impact--flight outcome and rally continuation while penalizing physically infeasible behavior. Three \emph{shaped} policies additionally receive rewards for a particular striking style, and three \emph{minimal-bias} policies are trained without them. The shaped policies also receive a small set of \emph{engineered observations}: task-specific quantities, such as cyclic phase, that we compute from the physical state rather than requiring the policy to infer them. The minimal-bias recipe removes these observations together with the style rewards. This comparison checks sensitivity to the bundled training recipes; it does not isolate individual rewards or remove the core task prior. The full reward and observation audit is reported in Appendix~\ref{app:reward}.

\textbf{Qualified execution traces.}
Trace analysis is meaningful only for policies that solve the intended task. We therefore evaluate checkpoints with a frozen qualification procedure before inspecting candidate-variable results. The qualification procedure tests valid bouncing, recoverable rise, rally survival, contracting cycle-to-cycle return dynamics, and absence of falls. These criteria operationalize sustained, dynamically stable ball bouncing established in prior work~\cite{sternad2001bouncing, dijkstra2004dialogue, wei2007passive}, together with task-specific recoverability and humanoid-feasibility constraints. All three shaped and all three minimal-bias policies pass the qualification procedure. Across the held-out evaluations of all six policies, valid-bounce proportions range from $.942$ to $.996$, target-rise proportions from $.851$ to $.981$, and rally survival from $.832$ to $.981$. All policies show contracting cycle-rise dynamics ($|\lambda|=.042$--$.623$) and zero falls. Exact thresholds and interval estimators are reported in Appendix~\ref{app:qualification}.

\subsection{Prioritizing Candidate Control Relations}
\label{subsec:candidate-variables}
\label{subsec:regulated-relations}

\begin{table*}[tb]
  \centering
  \small\sffamily
  \renewcommand{\arraystretch}{1}
  \setlength{\tabcolsep}{2pt}
  \caption{Operational definitions of the eight RQ1 candidate variables.}
  \label{tab:candidate-state}
  \resizebox{\linewidth}{!}{%
  \begin{tabular}{
  !{\color{black!20}\vrule width \arrayrulewidth}
  >{\centering\arraybackslash}m{4.0cm}
  !{\color{black!20}\vrule width \arrayrulewidth}
  >{\centering\arraybackslash}m{8.6cm}
  !{\color{black!20}\vrule width \arrayrulewidth}
  >{\centering\arraybackslash}m{5.3cm}
  !{\color{black!20}\vrule width \arrayrulewidth}
  }
  \arrayrulecolor{black!20}
  \hline
  \textbf{Candidate} & \textbf{Operational definition} & \textbf{Sign / reference} \\
  \hline
  Impact phase & Paddle phase in its position--velocity plane & Episode-centered and scaled \\
  \cline{1-3}
  Relative phase & Ball phase minus paddle phase & Wrapped to $(-\pi,\pi]$ \\
  \cline{1-3}
  Paddle deceleration & Negative vertical paddle acceleration & Positive = slowing \\
  \cline{1-3}
  Contact height & Ball height relative to paddle & Positive = ball above paddle \\
  \cline{1-3}
  Horizontal contact offset & Planar distance from paddle center to ball & Unsigned \\
  \cline{1-3}
  Paddle normal velocity & Paddle velocity projected on its face normal & Positive along $+$normal \\
  \cline{1-3}
  Paddle levelness & Vertical component of paddle unit normal & $+1$ = face-up \\
  \cline{1-3}
  Incoming ball vertical velocity & Ball vertical velocity before contact & Signed; incoming task context \\
  \hline
  \end{tabular}%
  }
\end{table*}

\textbf{Candidate state.}
For each valid impact cycle $k$, we construct $x_k\in\mathbb{R}^{8}$ from the eight domain-informed task variables in Table~\ref{tab:candidate-state}. The set deliberately mixes brief impact-dynamic variables with visually salient geometric variables. All variables are sampled at the focal impact except incoming ball vertical velocity, which is read one control step earlier on the descending arc. Each candidate is standardized within a policy. We center the following apex around that policy's operating region,
\begin{equation}
    g_k=(A_k-\bar A)/s_A,
    \quad
    \delta x_k^{(i)}=(x_k^{(i)}-\bar{x}_i)/s_i.
    \label{eq:centered-policy-state}
\end{equation}
The analysis then proceeds in three steps.

\begin{figure*}[h]
    \centering
    \includegraphics[width=\linewidth]{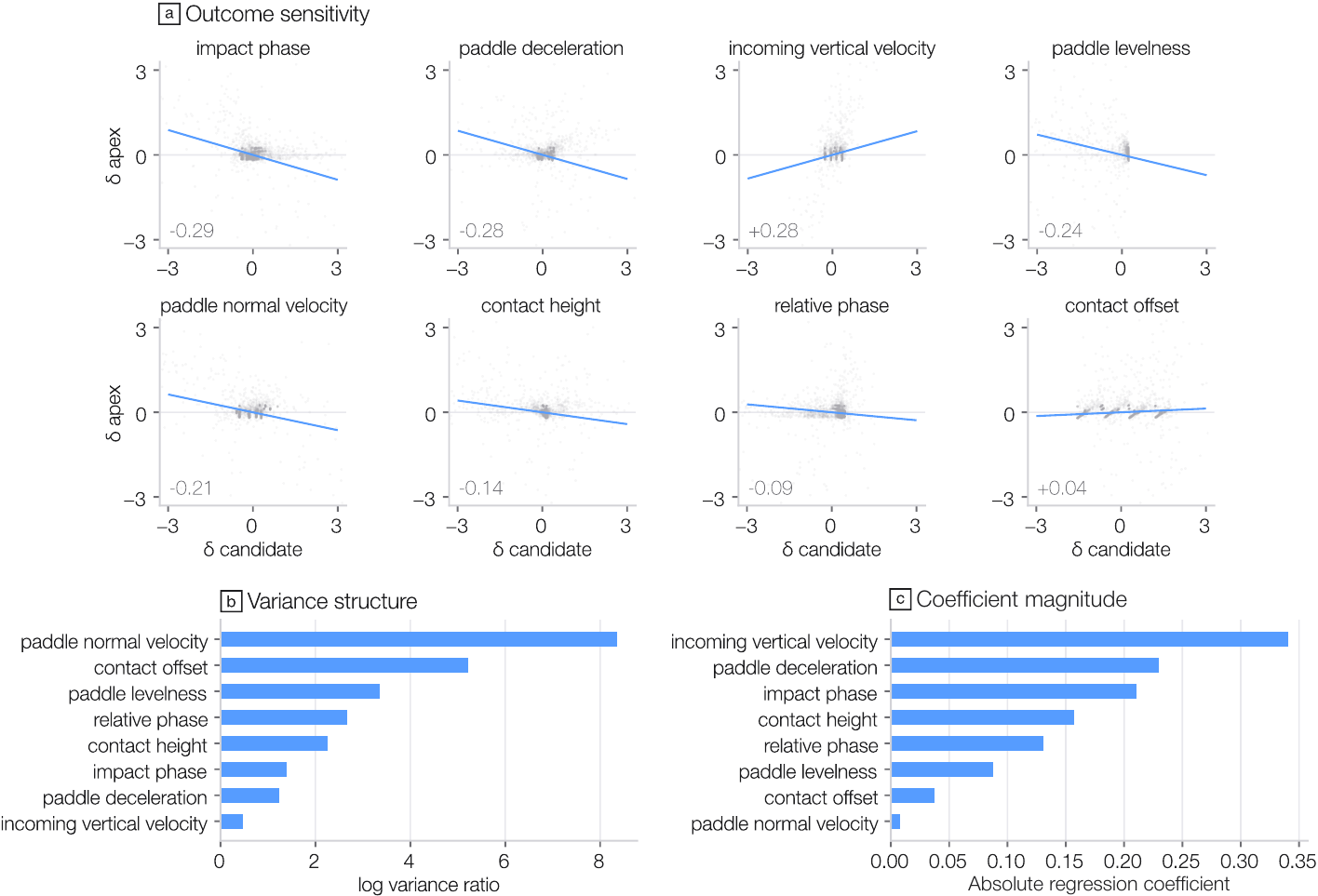}
    \caption{Outcome and variance estimates for a representative minimal-bias policy~(U201; 3,584 valid cycles over 105 episodes; leave-one-episode-out $R^2=0.214$). (a) Standardized deviations in each candidate variable against next-cycle apex deviation, with fitted slopes. (b) UCM variance ratio $R_i=\log(V_{\mathrm{UCM}}^{(i)}/V_{\perp}^{(i)})$; larger values indicate greater variation along outcome-preserving directions. (c) Absolute standardized regression coefficient $|\hat J_i|$. The normalized squared loading $L_i$ used for the common ranking has the same order but a different scale.}
    \Description{Panel a plots marginal relations to the following apex. Panel b shows coordinate variance ratios relative to the fitted outcome direction. Panel c shows absolute standardized regression coefficients in the same policy; it does not plot normalized squared loadings.}
    \label{fig:regulation-estimates}
\end{figure*}

\textbf{Step 1: fit local outcome association.}
We fit one standardized ridge model to all eight candidates,
\begin{equation}
 \hat J^{\top}=\arg\min_{\beta}\sum_{k=1}^{N}
 (g_k-\beta^{\top}\delta x_k)^2+\lVert\beta\rVert_2^2.
 \label{eq:local-jacobian}
\end{equation}
Here $s_i$ and $s_A$ are population standard deviations over complete valid cycles,
and the ridge penalty is one. $\hat J$ is a fitted association vector, not an
identified physical derivative or intervention effect. We use $J=\hat J$ below
only to describe the geometry of this local linear approximation. Figure~\ref{fig:regulation-estimates}a
shows each candidate's marginal relation to the following apex. Figure~\ref{fig:regulation-estimates}c shows
the coefficient magnitudes from the joint fit used for ranking.

The normalized outcome-sensitive direction is
\begin{equation}
    u=\frac{J^{\top}}{\lVert J\rVert}.
    \label{eq:task-direction}
\end{equation}
A displacement parallel to $u$ has the largest predicted outcome change per unit standardized displacement under the fitted model. A displacement $v$ satisfying
\begin{equation}
    Jv=0
    \label{eq:ucm-null}
\end{equation}
lies, to first order, in an outcome-preserving direction. This null space is the uncontrolled manifold (UCM) associated with the chosen task outcome~\cite{scholz1999uncontrolled,muller2004decomposition}.

\textbf{Step 2: characterize the geometry of successful variability.}
UCM analysis asks whether the variability that remains during successful execution is preferentially expressed in directions that preserve the outcome. We decompose
\begin{equation}
    \delta x_k
    =
    \underbrace{(u^{\top}\delta x_k)u}_{\delta x_{\perp,k}}
    +
    \underbrace{\left[I-uu^{\top}\right]\delta x_k}_{\delta x_{\mathrm{UCM},k}},
    \label{eq:ucm-decomposition}
\end{equation}
with corresponding variance
\begin{equation}
\begin{aligned}
    V_{\perp}=\mathbb{E}\!\left[\lVert\delta x_{\perp,k}\rVert^2\right], \quad V_{\mathrm{UCM}}=\frac{1}{d-1}\, \mathbb{E}\!\left[\lVert\delta x_{\mathrm{UCM},k}\rVert^2\right],
\end{aligned}
\label{eq:ucm-variance}
\end{equation}
where $d=8$. $V_{\perp}$ captures variation along the locally outcome-sensitive direction; $V_{\mathrm{UCM}}$ captures variation absorbed by the outcome-preserving subspace. Projecting this geometry back onto candidate $i$ gives
\begin{equation}
    R_i
    =
    \log
    \frac{\max(V_{\mathrm{UCM}}^{(i)},\varepsilon)}
         {\max(V_{\perp}^{(i)},\varepsilon)}.
    \label{eq:per-dim-ucm-score}
\end{equation}
Larger $R_i$ indicates a larger ratio of the two projected coordinate variances. Both projections use the direction fitted in Step~1. Correlation among candidates can change their ordering under $-R_i$, even after standardization (Figure~\ref{fig:regulation-estimates}b,~\ref{fig:regulation-estimates}c). Agreement with the loading rank therefore measures sensitivity to the choice of statistic within the same traces.

\textbf{Step 3: characterize action response and cycle dynamics.}
For the four candidates that involve the ball (relative phase, contact height, horizontal contact offset and incoming ball vertical velocity), we estimate a signed gain: whether the policy's change in action opposes or reinforces a change in that candidate. The four paddle-only candidates are coupled to the action command, so a gain for them would be circular. For cycle dynamics, we fit two return maps per policy that predict the next cycle from the current one, for ball apex height alone and for apex height together with relative phase. Each map summarizes how quickly deviations decay for the system as a whole, not for a single candidate. Neither diagnostic enters the ranking: paddle deceleration and normal velocity, which have neither, receive the same primary score as every other candidate. Figure~\ref{fig:regulation-estimates} separates outcome association from variance geometry. We use one primary statistic for all candidates,
\begin{equation}
 L_i=\frac{\hat J_i^2}{\sum_{j=1}^{8}\hat J_j^2},
 \label{eq:primary-loading}
\end{equation}
where $\hat J$ is the standardized ridge outcome coefficient vector. Ranking uses full-precision $L_i$, descending, with average ranks for exact ties. This is local multivariate association with the following apex, not an identified causal effect. $|\hat J_i|$ gives the same ordering; the Jacobian-derived variance ratio is not independent confirmation. The choice of ranking criterion is exploratory, and Appendix~\ref{app:common-c1-proposal} separates metric sensitivity from aggregation sensitivity.

\subsection{Replication and Bias Control}
\label{subsec:relation-output}

\textbf{Reward-bias control.}
High outcome loading for a directly rewarded variable can reflect the training recipe as well as task dynamics. We therefore analyze two reward conditions,
\begin{equation}
    r_t^{\mathrm{shaped}}
    =r_t^{\mathrm{core}}+r_t^{\mathrm{style}},
    \quad
    r_t^{\mathrm{minimal}}
    =r_t^{\mathrm{core}}.
    \label{eq:reward-conditions}
\end{equation}
The minimal-bias recipe removes both sources of movement-specific prior: the eight strike-manner reward terms and the engineered cyclic-phase observations. In particular, horizontal contact offset remains part of the core task reward, whereas the paddle deceleration and paddle normal velocity candidates are not movement-specifically rewarded or supplied through the engineered cyclic-phase block in the minimal-bias recipe. Both recipes also retain a core reward for returning the ball to a hittable, descending state, so the minimal-bias recipe is not a reward-free control. Its purpose is narrower: to test whether a candidate relation survives when explicit incentives for a particular movement realization are removed. Appendix~\ref{app:reward} gives the complete reward and observation audit.

\begin{figure*}[tb]
    \centering
    \includegraphics[width=\linewidth]{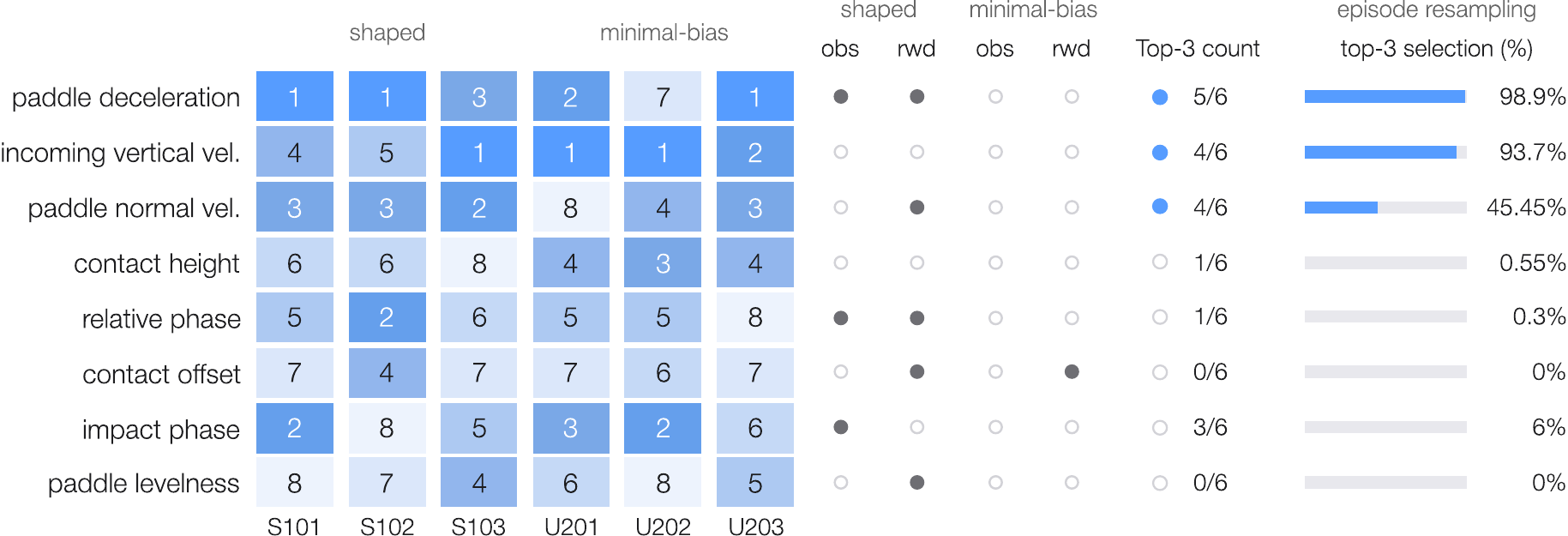}
    \caption{Candidate association with the next ball apex in six policies. Each cell ranks one of eight candidates by normalized squared ridge loading (1 is highest). Filled gray dots mark inclusion in the engineered observations~(obs) or reward~(rwd). Top-3 count gives the number of policies ranking the candidate in their first three. A filled blue dot marks at least four policies including one minimal-bias policy. Bars show how often the primary top-three rule selected the candidate in 2,000 episode-cluster resamples.}
        \Description{Six rank columns align with training-input indicators, a top-three policy count, and an episode-bootstrap selection rate. Deceleration is in the top three in five policies. Normal velocity and incoming velocity each appear in four, with selection rates of 45.45 and 93.7 percent.}
    \label{fig:cross-policy-replication}
\end{figure*}

\textbf{Cross-policy convergence.}
We use a top-three-in-four-of-six rule, including at least one minimal-bias policy, as a descriptive replication screen. A candidate meeting this rule has replicated high outcome loading; failure to meet it does not show that a candidate is irrelevant to the outcome. Figure~\ref{fig:cross-policy-replication} shows the common ranks and bootstrap screen retention; alternative metrics are evaluated in Appendix~\ref{app:common-c1-proposal}. We refit standardization and regression in 2,000 episode-cluster bootstrap resamples per fixed policy, including episodes without complete valid cycles. Intervals are pointwise and conditional on these six policies.

\textbf{Observed pattern.}
Deceleration ranked in the top three in five policies and passed the cross-policy screen in 98.9\% of resamples. Normal velocity met the point-estimate screen in four policies, but three of these were shaped policies whose strike rewards reference it; among minimal-bias policies it reached the top three only in U203. It ranked in the top two in only one policy and passed the primary screen in 45.45\% of resamples. Incoming ball velocity ranked in the top three in four policies, including all three minimal-bias policies, with 93.7\% bootstrap selection. This last variable describes the ball arriving before the focal contact. It supplies context for explaining the movement.

Ranking by variance geometry changed four of 48 ranks and preserved the top-three set in each policy. Absolute marginal correlation selected the same three candidates across policies, although its within-policy ordering differed. These loading-based counts and resampling rates form the policy packet supplied to the VLMs (\S\ref{subsec:vlm-externalization}). The results prioritize relations for explanation and subsequent testing and leave open whether performers actively regulate a particular variable.
\section{Externalization Study}
\label{sec:externalization}
This section examines how human observers and VLMs externalize relations from the same recorded performances (\textbf{RQ2}). Both sources explain the same eight performance pairs under the same two elicitation formats: \emph{unstructured}, in their own words, or \emph{structured}, with the semantic roles of an explanation made explicit. The format comparison examines whether making these roles explicit changes what each source articulates. Human observers are randomly assigned to one format. For VLMs, each format is further crossed with performance-only, policy-informed, and literature-informed task knowledge. Accounts from both sources are represented in the same semantic schema and are evaluated for structural completeness, observational accuracy in the measured performances, and counterfactual intervention in \S\ref{sec:validation}.

\subsection{Study Overview and Participants}
\label{subsec:externalization-overview}
The study involved viewing (for humans) or submitting to (for VLMs) matched pairs of videos depicting successful and unsuccessful human performance of the ball-bouncing task. The data set of videos used for this purpose is described in \S\ref{subsec:human-capture}. We presented pairs of videos as explanations are often contrastive: what explains an outcome is commonly expressed relative to an alternative---why this outcome rather than another~\cite{miller2019explanation}. By including one successful (i.e., outcome-preserving performance) of sustained bouncing and one unsuccessful (i.e., outcome-losing performance) in which a rally terminates with a loss of control, we consistently provide examples of such contrastive performance that may facilitate the generation of apt accounts of performance. Each success--failure pair is constructed from a single performer and matched on pre-impact task context, such as the incoming ball state; different pairs may originate from different performers. Paddle, body, and other execution variables remain unconstrained because these differences may themselves explain the contrasting outcomes.

We recruited 32 participants~($14$ female; mean age $22.53$ years; $\sigma=3.73$; Table~\ref{tab:externalization-participants}). Participants were randomly assigned to one of two between-subject elicitation conditions, unstructured or structured (16 per condition), using an allocation sequence generated before recruitment, balanced within counterbalancing cells and indexed by participant ID. Participants remained in the same condition for all eight performance pairs. This between-subject design prevents exposure to the explicit reporting structure from changing how participants subsequently formulate an unstructured explanation. Before the video task, participants complete a brief paddle--ball familiarization followed by three baseline bouncing trials, and we record prior experience in table tennis, badminton, tennis, juggling, and related activities. Across participants, the mean baseline bouncing count was 68.83 ($\sigma=49.59$). We found no detectable baseline difference between the unstructured~($\mu=67.83$, $\sigma=46.72$) and structured groups~($\mu=69.83$, $\sigma=53.82$), Welch's $t(29.42)=-0.11,\,p=.911$, 95\% CI $[-38.42,\,34.42]$, Hedges' $g=-0.04$; a Mann--Whitney sensitivity analysis gave the same conclusion ($U=134.5,\,p=.821$). These imprecise baseline estimates do not establish equivalence.  Each participant completes all eight matched-pair trials and contributes one primary externalization for each pair, yielding $32\times8=256$ human externalization responses. Pair order and the placement of the successful and unsuccessful performances are counterbalanced across participants within each condition. All study procedures were approved by the institutional review board. Each experimental session lasted approximately 40 minutes, and participants received 10~USD in compensation.


\begin{table*}[tb]
  \centering
  \small\sffamily
  \renewcommand{\arraystretch}{1.05}
  \setlength{\tabcolsep}{4pt}
  \setlength{\arrayrulewidth}{0.3pt}
  \caption{Demographics and pre-study paddle--ball bouncing performance of the externalization-study participants. Bounce counts are reported as the mean~($\sigma$) across three pre-study trials.}
  \label{tab:externalization-participants}
  \arrayrulecolor{black!20}
  \begin{tabular}{
    !{\color{black!20}\vrule width \arrayrulewidth} c
    !{\color{black!20}\vrule width \arrayrulewidth} c
    !{\color{black!20}\vrule width \arrayrulewidth} c
    !{\color{black!20}\vrule width \arrayrulewidth} c
    !{\color{black!40}\vrule width \arrayrulewidth} c
    !{\color{black!20}\vrule width \arrayrulewidth} c
    !{\color{black!20}\vrule width \arrayrulewidth} c
    !{\color{black!20}\vrule width \arrayrulewidth} c
    !{\color{black!20}\vrule width \arrayrulewidth}
  }
  \hline
  \textbf{Alias} & \textbf{Gender} & \textbf{Age} & \textbf{Mean bounce count ($\sigma$)} & \textbf{Alias} & \textbf{Gender} & \textbf{Age} & \textbf{Mean bounce count ($\sigma$)} \\
  \hline
  P1  & Male   & 25 & 79.7~(66.2)  & P17 & Male   & 24 & 95.0~(51.6) \\ \hline
  P2  & Male   & 29 & 21.7~(14.0)  & P18 & Female & 21 & 20.7~(15.9) \\ \hline
  P3  & Male   & 20 & 138.7~(5.0)  & P19 & Male   & 20 & 146.0~(1.7) \\ \hline
  P4  & Male   & 39 & 132.3~(7.1)  & P20 & Male   & 23 & 114.3~(1.5) \\ \hline
  P5  & Male   & 22 & 13.0~(2.6)   & P21 & Female & 20 & 14.0~(8.2) \\ \hline
  P6  & Male   & 25 & 120.0~(6.6)  & P22 & Male   & 23 & 126.0~(1.0) \\ \hline
  P7  & Female & 22 & 53.3~(14.2)  & P23 & Female & 20 & 24.3~(18.9) \\ \hline
  P8  & Female & 22 & 8.7~(6.0)    & P24 & Female & 19 & 74.0~(70.5) \\ \hline
  P9  & Male   & 20 & 33.3~(7.4)   & P25 & Male   & 24 & 66.3~(69.0) \\ \hline
  P10 & Female & 19 & 114.3~(5.7)  & P26 & Female & 22 & 109.0~(2.6) \\ \hline
  P11 & Male   & 22 & 44.7~(45.0)  & P27 & Female & 22 & 128.3~(20.2) \\ \hline
  P12 & Male   & 25 & 150.0~(4.4)  & P28 & Male   & 19 & 6.7~(2.1) \\ \hline
  P13 & Female & 22 & 9.3~(9.3)    & P29 & Female & 21 & 44.7~(37.3) \\ \hline
  P14 & Male   & 23 & 72.3~(47.6)  & P30 & Female & 23 & 5.0~(4.6) \\ \hline
  P15 & Male   & 24 & 68.7~(29.0)  & P31 & Female & 21 & 126.0~(1.0) \\ \hline
  P16 & Male   & 19 & 5.0~(1.0)    & P32 & Female & 21 & 37.3~(31.4) \\ \hline
  \end{tabular}
\end{table*}

\subsection{Human Performance Capture for Reference}
\label{subsec:human-capture}
To construct the performance corpus independently of the externalization study, we recruit 10 right-handed \emph{source performers}~($4$ female; mean age of $26.4$ years; $\sigma=3.2$) solely to generate the human performance data. Source performers are qualified on the paddle--ball task itself rather than by related sports experience alone. Prior work on rhythmic ball bouncing characterizes skilled performance in terms of sustained interaction and stable task dynamics~\cite{sternad2001bouncing, dijkstra2004dialogue}, while broader work on motor skill emphasizes reliable task outcomes despite variability in the movements that produce them~\cite{muller2004decomposition}. Because this literature does not provide a universal expertise cutoff for our physical task, we use an operational qualification criterion: after a 5-min familiarization, a performer must demonstrate at least 30 consecutive valid bounces within 60-sec in at least two of three screening trials. A valid bounce follows the same event definition used in \S\ref{sec:robot-probe}: impact, separation, free flight, apex, and descending return. Detailed demographic information and task performance are reported in Table~\ref{tab:source-performers}.

\begin{table*}[tb]
  \centering
  \small\sffamily
  \renewcommand{\arraystretch}{1}
  \setlength{\tabcolsep}{2pt}
  \caption{Demographics, relevant prior experience, and task performance of the source performers.}
  \label{tab:source-performers}
  \resizebox{\linewidth}{!}{%
  \begin{tabular}{
  !{\color{black!20}\vrule width \arrayrulewidth}
  >{\centering\arraybackslash}m{0.9cm}
  !{\color{black!20}\vrule width \arrayrulewidth}
  >{\centering\arraybackslash}m{1.1cm}
  !{\color{black!20}\vrule width \arrayrulewidth}
  >{\centering\arraybackslash}m{0.7cm}
  !{\color{black!20}\vrule width \arrayrulewidth}
  >{\centering\arraybackslash}m{7.2cm}
  !{\color{black!20}\vrule width \arrayrulewidth}
  >{\centering\arraybackslash}m{3.8cm}
  !{\color{black!20}\vrule width \arrayrulewidth}
  >{\centering\arraybackslash}m{2.8cm}
  !{\color{black!20}\vrule width \arrayrulewidth}
  }
  \arrayrulecolor{black!20}
  \hline
  \textbf{Alias} & \textbf{Gender} & \textbf{Age} & \textbf{Relevant experience} & \textbf{Mean rally duration ($\sigma$) [sec]} & \textbf{Mean rally count ($\sigma$)} \\
  \hline
  PF1 & Male & 29 & Table tennis $>$1 year; tennis 2 months & 46.0~(16.51) & 113.2~(43.6) \\ \cline{1-6}
  PF2 & Female & 24 & Badminton 3 years; juggling & 41.2~(21.73) & 93.6~(47.02) \\ \cline{1-6}
  PF3 & Male & 27 & Table tennis 1 month & 39.7~(16.59) & 92.0~(37.67) \\ \cline{1-6}
  PF4 & Male & 25 & Table tennis 1 year; badminton 3 years & 60.0~(7.31) & 139.7~(18.37) \\ \cline{1-6}
  PF5 & Male & 32 & Table tennis 4 months; badminton 2 years & 46.0~(20.26) & 90.9~(37.49) \\ \cline{1-6}
  PF6 & Male & 29 & Table tennis 3 months; badminton 5 years & 57.5~(12.86) & 160.8~(36.54) \\ \cline{1-6}
  PF7 & Female & 25 & Table tennis 6 months; badminton 2 years & 58.4~(15.92) & 136.9~(41.79) \\ \cline{1-6}
  PF8 & Female & 24 & Table tennis 3 months & 54.0~(14.79) & 104.1~(36.16) \\ \cline{1-6}
  PF9 & Male & 21 & Table tennis 6 years; badminton 2 years; juggling & 56.0~(11.17) & 110.8~(22.66) \\ \cline{1-6}
  PF10 & Female & 28 & Table tennis 2 months; badminton 2 years; tennis 2 months & 25.0~(13.94) & 45.4~(25.38) \\ \hline
  \end{tabular}%
  }
\end{table*}

\begin{figure*}[tb]
    \centering
    \includegraphics[width=\linewidth]{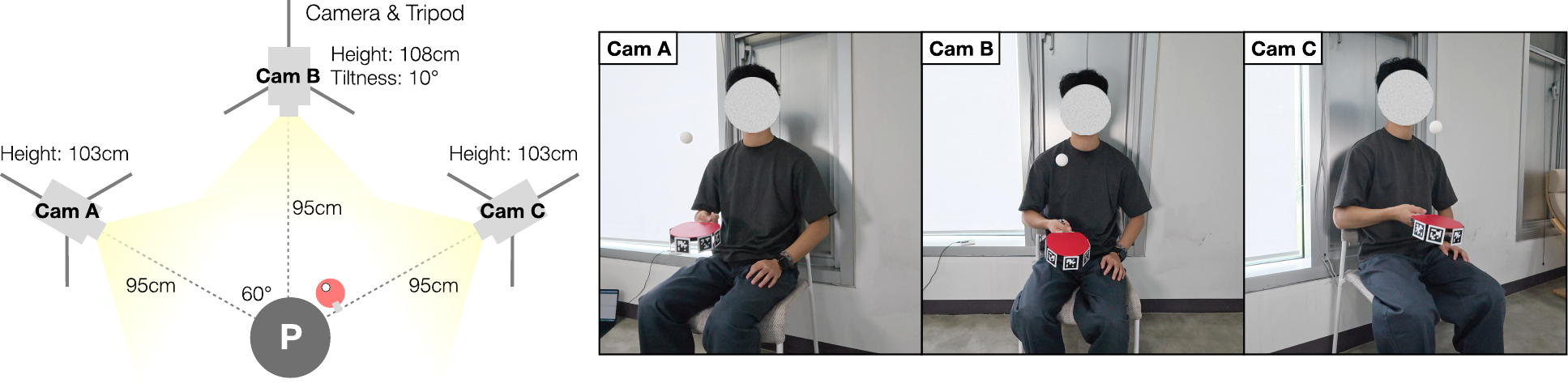}
    \caption{Recording environment, camera configuration, and representative views used to capture human paddle--ball performance.}
    \Description{A paddle--ball recording setup with synchronized cameras and example views of human performance used for reconstruction.}
    \label{fig:recording-env}
\end{figure*}

We record the paddle--ball interaction using three fixed DJI Osmo Action 6 cameras\footnote{\url{https://www.dji.com/osmo-action-6}} at 4K/120~FPS. The three-view configuration provides complementary viewpoints and a geometric baseline for reconstructing the participant, paddle, and ball while reducing occlusion around the paddle--ball interaction. The cameras remain fixed throughout each recording session. Their streams are temporally aligned using repeated optical LED pulses generated from a common timing signal and spatially calibrated into a shared metric coordinate frame using a ChArUco board~\cite{garrido2014aruco}. The recording environment, camera arrangement, and representative footage from each view are shown in Figure~\ref{fig:recording-env}.

The synchronized recordings are processed to reconstruct the performance in a common spatial and temporal reference frame. A rigid AprilTag~3 marker configuration attached to the paddle supports estimation of its pose~\cite{krogius2019flexible}; SAM~2.1~\cite{ravi2024sam2} supports visual tracking of the paddle and ball; and Sapiens2~\cite{khirodkarsapiens2} is used to recover body and right-arm pose from the multi-view recordings. These measurements are fused with the calibrated multi-view geometry to recover the task quantities required for subsequent analyses. The primary quantitative measurements focus on the paddle--ball interaction around impact, while body reconstruction provides complementary kinematic context.

From the results, we first identify eligible successful and failed focal events using task outcomes for the following externalization study. A failed candidate contains a focal impact followed by loss of the rally, whereas a successful candidate contains a matched focal impact followed by continued valid bouncing. Candidate pairs are screened for sufficient reconstruction quality and matched on pre-impact context without explicitly selecting for any particular paddle or body relation. We retain variation across the eligible contrasts rather than selecting clips to instantiate the policy-derived candidate relations. Eight pairs are then selected for the externalization study and held out from any shared-space fitting or other procedures that could use their clip-specific measurements to construct the comparison itself.

\subsection{Representing an Externalized Control Relation}
\label{subsec:externalization-definition}
Natural-language accounts can express the same performance relation using substantially different wording. We therefore require a common representation that supports comparison across human and VLM accounts and, subsequently, comparison with measured performance evidence. Importantly, we do not treat the representation below as a new theoretical model of externalization. Instead, we use it as a minimal operational synthesis of information repeatedly emphasized across established knowledge-elicitation and explanation literatures. Cognitive Task Analysis~(CTA) and the Critical Decision Method~(CDM) emphasize eliciting task-relevant information and critical cues, including perceptual and conceptual discriminations, and locating consequential information within an event timeline~\cite{klein1989critical, hoffman1998critical}. Work on contrastive explanation further shows that explanations are commonly organized relative to an alternative---why one outcome rather than another---motivating an explicit representation of how the identified information differs between the paired performances~\cite{miller2019explanation}. Finally, research on self-explanation shows that productive explanations relate observed actions or information to broader principles and consequences~\cite{chi1989self, chi1994eliciting}, while work on the structure of explanation emphasizes that explanations do more than describe co-occurring observations: they express a claimed explanatory, often causal, relation between what occurred and what is to be explained~\cite{lombrozo2006structure}.

We operationalize these recurring requirements at the level of a single clip-specific proposition. For source $s$, performance pair $q$, and proposition $j$, we represent an externalized relation as
\begin{equation}
    P_{s,q,j}
    =
    \langle
        c_{s,q,j},
        d_{s,q,j},
        \tau_{s,q,j},
        r_{s,q,j}
    \rangle,
    \label{eq:externalization-proposition}
\end{equation}
where $c$ denotes the task-related information identified as relevant, $d$ how that information is claimed to differ between the two performances, $\tau$ the event or interval at which the difference is claimed to occur or matter, and $r$ the claimed relation between that difference and the observed outcome.

The four fields therefore distinguish increasingly specific information in a clip-level explanation. Naming a task factor alone does not specify how the performances differ; a factor and direction do not identify when the difference matters in a continuous embodied interaction; and a temporally localized difference does not by itself state why that difference is considered explanatory of the contrasting outcome. The tuple is consequently intended as a coding and elicitation schema for a testable clip-specific claim, not as a claim that externalization inherently consists of four components.

The presence of $c$, $d$, $\tau$, and $r$ indicates what a source explicitly articulated, not whether the account is correct. A structurally complete proposition may subsequently be contradicted by the measured performance, whereas a less complete proposition may nevertheless identify a relation supported by the data. Whether the stated relation is observationally present and whether manipulating it changes the outcome are therefore evaluated separately in \S\ref{sec:validation}. 

\begin{table*}[tb]
  \centering
  \small\sffamily
  \renewcommand{\arraystretch}{1}
  \setlength{\tabcolsep}{2pt}
  \caption{Operational fields used to represent a clip-level externalization. The four fields synthesize recurring requirements from knowledge-elicitation and explanation research and define the semantic content coded from an account.}
  \label{tab:externalization-fields}
  \resizebox{\linewidth}{!}{%
  \begin{tabular}{
  !{\color{black!40}\vrule width \arrayrulewidth}
  >{\centering\arraybackslash}m{2.4cm}
  !{\color{black!20}\vrule width \arrayrulewidth}
  >{\centering\arraybackslash}m{6cm}
  !{\color{black!20}\vrule width \arrayrulewidth}
  >{\centering\arraybackslash}m{4.7cm}
  !{\color{black!20}\vrule width \arrayrulewidth}
  >{\centering\arraybackslash}m{6.4cm}
  !{\color{black!40}\vrule width \arrayrulewidth}
  }
  \arrayrulecolor{black!40}
  \hline
  \textbf{Element} &
  \textbf{Operational definition} &
  \textbf{Example in paddle--ball bouncing} &
  \textbf{Rationale} \\
  \hline
  \arrayrulecolor{black!20}

  Task factor $c$ &
  Task-related information identified as relevant to the different outcomes. &
  \textbf{Paddle normal velocity} at impact. &
  Critical cues and task-relevant information in CTA and CDM~\cite{klein1989critical, hoffman1998critical}. \\
  \cline{1-4}

  Direction $d$ &
  How the identified information is claimed to differ between the two performances. &
  Impact velocity was \textbf{lower} in the unsuccessful performance. &
  Contrastive explanation~\cite{miller2019explanation} and perceptual or conceptual discrimination in knowledge elicitation~\cite{klein1989critical}. \\
  \cline{1-4}

  Temporal anchor $\tau$ &
  The event or interval at which the stated difference is claimed to occur or matter. &
  The difference occurred \textbf{immediately before and at impact}. &
  Timeline reconstruction and localization of consequential events in CDM~\cite{hoffman1998critical}. \\
  \cline{1-4}

  Outcome relation $r$ &
  The claimed explanatory relation between the identified difference and the contrasting outcome. &
  Lower impact velocity was \textbf{associated with a smaller following-cycle rise}. &
  Explanatory and causal relations~\cite{lombrozo2006structure} and relational self-explanation~\cite{chi1989self, chi1994eliciting}. \\

  \arrayrulecolor{black!40}
  \hline
  \end{tabular}%
  }
\end{table*}


\subsection{Human Externalization Procedure}
\label{subsec:human-externalization}
The user study interface presents the two performances in each pair together using identical video evidence and playback controls in both elicitation conditions. The interface labels them neutrally as \emph{Performance A} and \emph{B}; neither performance is identified as successful or unsuccessful. Pair order and the assignment of two performances to the two display positions are automatically counterbalanced across participants. Participants are required to watch each complete performance pair at least five times before the response interface is enabled. After satisfying this minimum viewing requirement, they freely replay the pair further as needed while formulating their response. The interface itself serves only to enforce the presentation and response protocol; the experimental manipulation concerns how participants are asked to externalize their explanation.

\textbf{Unstructured condition.} Participants assigned to the unstructured condition receive a single open explanatory prompt: \emph{Please explain, in your own words, why you think the outcomes of these two performances differed. Focus on the single explanation that you consider most important. You may include any details you think are relevant.} No candidate factors, explanatory categories, policy-derived relations, technical vocabulary, or additional prompts are provided. Participants respond freely in natural language. Their accounts are subsequently coded using Eq.~\ref{eq:externalization-proposition}, allowing us to examine which elements they make explicit spontaneously.

\textbf{Structured condition.} Participants assigned to the structured condition receive the same explanatory objective, but the interface explicitly shows the four semantic roles defined above. Specifically, we ask to construct one primary explanation while considering the operational fields of Table~\ref{tab:externalization-fields}: (1) Task factor ($c$): What task-related information appears relevant to why the two performances produced different outcomes? (2) Direction ($d$): How did that information differ between the two performances? (3) Temporal anchor ($\tau$): When did the difference occur or matter relative to the paddle--ball interaction? (4) Outcome relation ($r$): How did the identified difference relate to the subsequent ball trajectory or rally outcome?

The structure provides only these semantic roles and their content-neutral definitions. It does not provide the paddle--ball examples shown in Table~\ref{tab:externalization-fields}. Participants supply the substantive content themselves and may formulate the four linked fields into one integrated natural-language explanation. The two conditions therefore have the same explanatory target and response space. They receive the same performance evidence, minimum five-viewing requirement, replay controls, and absence of correctness feedback; they differ only in whether the semantic structure of a clip-specific explanation must be constructed spontaneously or is made explicit as a reporting structure.

\subsection{VLM Externalization}
\label{subsec:vlm-externalization}
VLMs provide a second externalization source that can be evaluated against the same performance evidence and semantic representation as human accounts. In addition to placing VLM accounts alongside human accounts under corresponding elicitation structures, the VLM study examines whether task-level knowledge changes what a model externalizes from a particular human performance contrast, and whether the source of that knowledge matters. We compare knowledge independently derived from robot policy execution with knowledge drawn from published motor-control research on the same task. Importantly, both kinds of knowledge are provided as additional task context rather than used to fine-tune or modify the VLM itself. We therefore formulate the VLM study as a $2\times3$ factorial design crossing \emph{elicitation structure}~(unstructured vs.\ structured) with \emph{task knowledge}~(performance-only, policy-informed, or literature-informed).

\textbf{Model panel.}
We evaluate four VLMs chosen to represent complementary approaches to multimodal and video understanding rather than multiple variants of a single model family. \texttt{Qwen3-VL-8B-Instruct}~\cite{bai2025qwen3vl} provides explicit spatial--temporal position modeling and support for temporally grounded multimodal reasoning; \texttt{Gemma-4-12B-it}~\cite{gemma2026technical} provides a larger general-purpose, natively multimodal model; \texttt{LLaVA-NeXT-Video-7B-32K}~\cite{li2024llavanextinterleave} represents an image-centric multimodal architecture extended to video through ordered multi-frame representations; and \texttt{VideoLLaMA3-7B}~\cite{zhang2025videollama3} provides a complementary video-oriented architecture and training recipe.\footnote{The exact checkpoints are \href{https://huggingface.co/Qwen/Qwen3-VL-8B-Instruct}{\link{Qwen/Qwen3-VL-8B-Instruct}}, \href{https://huggingface.co/google/gemma-4-12B-it}{\link{google/gemma-4-12B-it}}, \href{https://huggingface.co/llava-hf/LLaVA-NeXT-Video-7B-32K-hf}{\link{llava-hf/LLaVA-NeXT-Video-7B-32K-hf}}, and \href{https://huggingface.co/DAMO-NLP-SG/VideoLLaMA3-7B}{\link{DAMO-NLP-SG/VideoLLaMA3-7B}}. The same checkpoint is used across all six experimental conditions for a given model.} The panel therefore varies model family, parameter scale, and the extent to which temporal video processing is explicitly incorporated into the model design. We use this diversity to examine whether externalization patterns hold across complementary architectures rather than to rank the models themselves. All models are run locally on an NVIDIA GeForce RTX~5070 Ti GPU~(16~GB VRAM)\footnote{\url{https://www.nvidia.com/en-us/geforce/graphics-cards/50-series/rtx-5070-family/}}. We select open-weight VLMs in the 7--12B parameter range so that every model and experimental condition can be executed under the same controlled inference environment. Our goal is to compare elicitation structure and task-knowledge source while keeping checkpoints, visual inputs, prompts, generation settings, and model versions fixed and reproducible across conditions.

\textbf{Visual input standardization.}
Every VLM receives the same eight held-out success--failure performance pairs shown to human participants, drawn from the same synchronized recordings. The model-facing stimuli preserve the same clip interval, Performance~A/B assignment, camera views, and full temporal range; neither performance is identified to the model as successful or unsuccessful.

Because the four architectures expose different visual input interfaces, we standardize the visual evidence rather than requiring an identical processor representation. Each source recording contains 720 frames at approximately 119.88 frames/s in each of three synchronized views. In an initial visual pass, each model describes twelve consecutive 60-frame windows per view, with Performances~A and B paired within a view, yielding 36 observations per model--pair. Each performance view is reduced to $298\times168$ pixels, and \texttt{VideoLLaMA3} encodes each window as ten consecutive six-frame segments. This pass covers the full source-frame range, although the final generation does not have simultaneous access to every original frame. The explanation prompt then includes the model's 36 window descriptions together with a neutrally labeled 60-frame A/B replay: a wide-view pass around the annotated opportunity followed by a magnified frontal revisit of an earlier part of that action. Original A/B clocks are printed into the images, the prompt states that the second pass rewinds time, and the processor receives the replay at 30 frames/s. For a given model--pair, all six conditions share the same window descriptions and replay. Thus, processor-specific representations may differ across architectures, but the underlying visual evidence is held constant. The identities and timestamps of presented frames, window order, input resolution, checkpoint identifier, prompt version, and generation settings are recorded for every response as provenance.

\textbf{Experimental conditions.}
We use a $2\times3$ factorial design crossing \emph{elicitation structure}~(unstructured vs.\ structured) with \emph{task knowledge}~(performance-only, policy-informed, or literature-informed), as summarized in Table~\ref{tab:vlm-conditions}. All conditions share a common instruction that defines a hit, miss, or lost rally as the outcome to explain and requests the single visible movement or incoming condition that best explains the contrast; the instruction distinguishes observation from inference and allows uncertainty. The unstructured conditions thus share the open explanatory objective of the human unstructured condition and request one short explanation in the model's own words, whereas the structured conditions additionally request the same content-neutral $c$--$d$--$\tau$--$r$ roles used with human participants, followed by a final explanation. Independently, the policy-informed conditions provide the frozen task-level candidate analysis from robot policy execution in \S\ref{sec:robot-probe}, the literature-informed conditions provide published task relations from motor-control research on rhythmic bouncing~\cite{dijkstra2004dialogue, schaal1996one, sternad2001bouncing}, and the performance-only conditions receive neither.

\begin{table*}[tb]
  \centering
  \normalsize\sffamily
  \renewcommand{\arraystretch}{1.1}
  \setlength{\tabcolsep}{2pt}
  \caption{The $2\times3$ VLM externalization design. Each cell lists only what it adds to the cell to its left or above it. No condition receives the failed side, measured A/B differences, or intervention results.}
  \label{tab:vlm-conditions}
  \resizebox{\linewidth}{!}{%
  \begin{tabular}{
  !{\color{black!40}\vrule width \arrayrulewidth}
  >{\centering\arraybackslash}m{2cm}
  !{\color{black!20}\vrule width \arrayrulewidth}
  >{\centering\arraybackslash}m{5.7cm}
  !{\color{black!20}\vrule width \arrayrulewidth}
  >{\centering\arraybackslash}m{5.7cm}
  !{\color{black!20}\vrule width \arrayrulewidth}
  >{\centering\arraybackslash}m{5.7cm}
  !{\color{black!40}\vrule width \arrayrulewidth}
  }
  \arrayrulecolor{black!40}
  \hline
  \textbf{Conditions} & \textbf{Performance-only} & \textbf{Policy-informed} & \textbf{Literature-informed} \\
  \hline
  \arrayrulecolor{black!20}
  \textbf{Unstructured} & Paired performance evidence and the common explanatory instruction. & Adds task-level candidate relations and their cross-policy stability from robot policy execution (\S\ref{sec:robot-probe}). & As policy-informed, with relations from published motor-control research in place of policy-derived relations. \\
  \cline{1-4}
  \textbf{Structured} & \multicolumn{3}{>{\centering\arraybackslash}m{17.4cm}!{\color{black!40}\vrule width \arrayrulewidth}}{As above, plus the structured scaffold in Table~\ref{tab:externalization-fields}.} \\
  \arrayrulecolor{black!40}
  \hline
  \end{tabular}%
  }
\end{table*}

The two factors are manipulated independently. The \emph{elicitation-structure} contrast examines whether explicitly specifying the semantic roles of a clip-specific explanation changes what the model articulates. The \emph{task-knowledge} contrast examines whether task-level knowledge changes what the model identifies from the same performance evidence, and the comparison between the two informed conditions examines whether the source of that knowledge matters. Crossing the factors further shows whether such knowledge is more useful when the model is explicitly scaffolded to specify what differed, in which direction, when it mattered, and how it related to the observed outcome.

Both informed contexts remain task-level rather than clip-specific. Neither identifies which supplied relation, if any, applies to the displayed pair, how it differs between Performance~A and Performance~B, when it matters, or what outcome it produces. To keep the two sources comparable, both packets use the same eight candidate definitions in the same order and distinguish paddle movement from incoming ball context. The policy packet reports each candidate's cross-policy top-three count and rounded bootstrap selection frequency, including the low stability of normal velocity; the literature packet summarizes impact and passive-stability relations with their scope and assumptions~\cite{dijkstra2004dialogue, schaal1996one, sternad2001bouncing}. Matching the presentation does not make the packets equally informative, and the comparison concerns their complete contents. When task-level knowledge is supplied, the model is instructed to weigh it by its strength and scope against the footage and is allowed to identify another observable relation if it better explains the displayed contrast. The supplied knowledge therefore indicates relations that may be worth inspecting rather than providing an answer key.

\textbf{Generation protocol.}
All six conditions are evaluated in independent model contexts so that an account produced for one condition, pair, or generation cannot influence another; no earlier explanation, outcome-identification answer, rating, or model-selected replay is included in a prompt. We fix model versions and use the same decoding settings across models: seed 0, temperature 0.2, top-$p$ 0.9, and a 512-token output budget. With four models, eight performance pairs, and six experimental conditions, one complete generation pass produces $4\times8\times6=192$ externalization accounts.
\section{Evaluating Explanations}
\label{sec:validation}
We ask three questions about the same primary proposition: (1) is it structurally complete, (2) does its stated contrast agree with the recorded performance, and (3) does an explicit intervention change its modeled consequence? The analysis includes 256 human explanations and 192 VLM explanations. Each response is linked across the three stages, whose denominators reflect their respective eligibility criteria.

\textbf{Coding procedure.}
The unit is the response's primary proposition or connected causal chain. We preserve quoted factor, comparative direction, event or interval, and consequence spans and test whether they belong to that same chain. A concluding explanation can identify the main claim; multiple competing mechanisms remain marked rather than combined into the most favorable interpretation. Present but role-invalid text differs from an absent role. Human judgment enters at two points: structural coding, and translating an explanation into a measured quantity or an intervention specification. The subsequent observational comparisons and intervention verdicts are computed from physical quantities: measured paddle, ball and body kinematics for observation, and simulated outcome changes against prespecified tolerances for intervention. The first author coded all responses, and a second coauthor independently coded a balanced sample of responses to assess the consistency of role coding (Appendix~\ref{app:coding-protocol}).

\subsection{Structural Completeness}
\label{subsec:structural-completeness}
Structural completeness establishes whether an explanation articulates a usable relation. Only complete explanations proceed to the intervention stage.

\begin{figure*}[tb]\centering
\includegraphics[width=\linewidth]{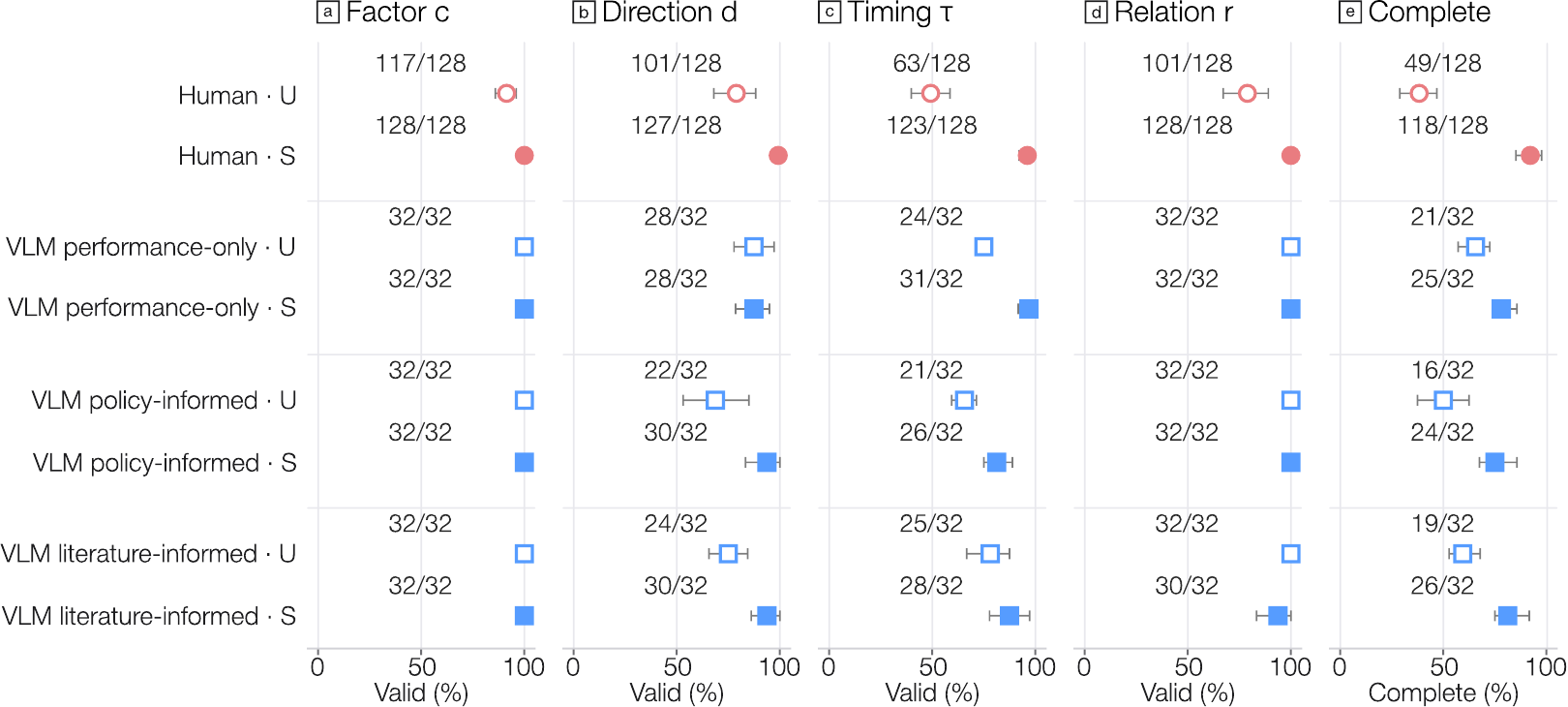}
\caption{Structural completeness by source and elicitation format. The first four panels count valid roles; the fifth requires all four roles and coherence. Pointwise 95\% percentile intervals resample observers within human conditions or six source-performer blocks with the four VLMs fixed (100,000 draws for VLMs). Intervals are conditional on the first author's coding and do not include coding uncertainty. U/S denote unstructured/structured elicitation.}
\Description{Human complete counts are 49 and 118 per 128. VLM complete counts per 32 for U and S are performance 21 and 25, policy 16 and 24, and literature 19 and 26.}
\label{fig:structural-completeness-roles}\end{figure*}

\textbf{Criterion and analysis.}
We identify quoted spans for the factor, direction, temporal anchor and outcome relation, then check that they form one coherent proposition. Each valid role contributes to its panel in Figure~\ref{fig:structural-completeness-roles}; a complete response requires all four roles and coherence. Coherence is an additional requirement: four valid roles do not make an explanation complete if those roles refer to incompatible accounts. An identifiable outcome such as a missed contact can be stated without an independently editable cause. Physical implementability is assessed at the intervention stage rather than inferred from completeness. For the human comparison, the bootstrap interval resamples observers within conditions~\cite{efron1993bootstrap}, conditional on the eight observed pairs. The exact comparison enumerates 65,536 exchanges of whole-observer labels within 16 counterbalance cells, preserving each observer's repeated responses~\cite{winkler2015multi}. This restricted permutation test assumes exchangeability of whole-observer labels within each counterbalance cell under the null. VLM contrasts hold the four models fixed and treat the eight pairs as six source-performer blocks, because two performers each contributed two pairs.

\textbf{Results.}
Human counts are 49/128 complete in the unstructured condition and 118/128 in the structured condition, a 53.9-point difference (95\% CI $[43.0,64.8]$; exact $p<.001$); additionally resampling source-performer blocks gives $[35.4,71.9]$ points. The largest human role difference concerns temporal anchors: 63/128 unstructured explanations supplied a valid anchor, compared with 123/128 structured explanations. Unstructured observers supplied valid factors in 117/128 responses and valid direction and outcome relations in 101/128 each. Coherence reduces 122 structured human responses with all four valid roles to 118 complete explanations.

In the VLM panel, 131/192 are complete: 56/96 unstructured and 75/96 structured. Structured counts exceed unstructured counts within each information package. Performance-only yields 46/64 complete explanations, policy-informed 40/64 and literature-informed 45/64.

\textbf{Interpretation.}
Structure yields more complete explanations for both humans and VLMs. Because the largest human role difference concerns temporal anchors, structure was especially associated with locating the proposed difference within the performance: a reporting scaffold helps articulate when a factor matters and how it relates to an outcome. Valid roles are not sufficient on their own; Figure~\ref{fig:structural-completeness-roles} distinguishes role coverage from their integration into a complete account. The policy package has a different profile, yielding fewer complete VLM accounts than performance-only or literature input; its contribution appears instead in observational alignment (\S\ref{subsec:observational-grounding}). A complete explanation is well formed, but it can still disagree with observation, which the next stage assesses.

\subsection{Observational Accuracy}
\label{subsec:observational-grounding}
Completeness does not establish that a stated contrast agrees with the recorded performance. Observational accuracy tests this agreement.

\begin{figure*}[tb]\centering
\includegraphics[width=\linewidth]{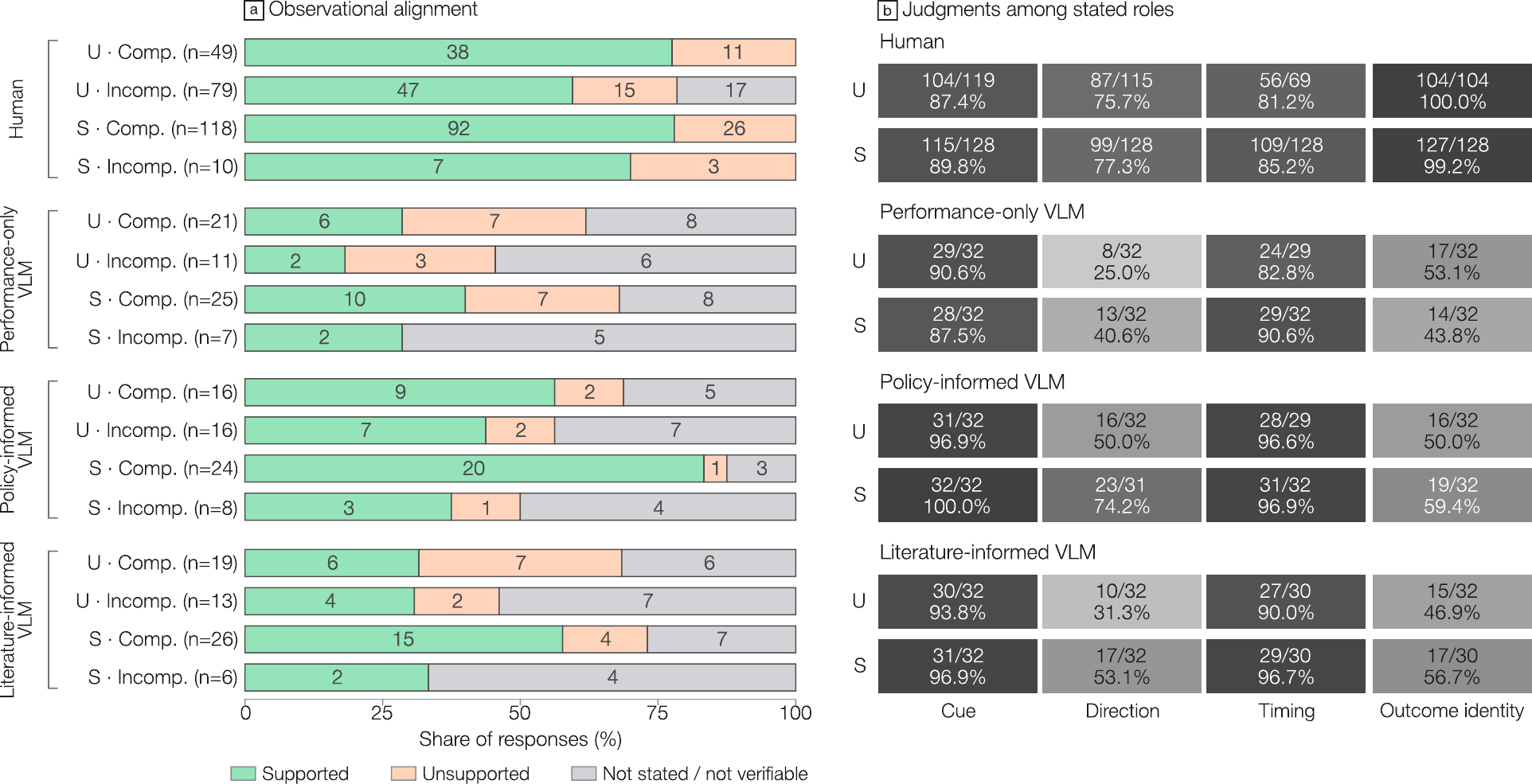}
\caption{Observational accuracy of human and VLM explanations. (a) separates complete and incomplete answers and derives response alignment from cue and direction judgments. Grey marks roles not stated or stated claims that the available evidence could not verify. (b) reports aligned judgments among stated roles, including insufficient-evidence judgments in the stated denominator.}
\Description{Supported response counts are 85 and 99 per 128 for human U and S, and per 32 for VLM U and S, performance 8 and 12, policy 16 and 23, literature 10 and 17. Each response also has cue, direction, timing, and outcome judgments.}
\label{fig:og}\end{figure*}

\textbf{Criterion and analysis.}
Observation concerns the event or interval identified by the explanation, rather than a search over the entire recording for any matching movement. For each human and VLM answer, we examine whether its cue is present, whether the direction of the A/B contrast is correct there, whether the temporal reference fits, and whether the stated outcome occurs, yielding 1,024 human and 768 VLM role judgments. Each stated cue and direction is compared with the corresponding measured quantity in the synchronized recordings and reconstructed paddle, ball, and body data. Unavailable or ambiguous measurements do not become positive evidence. Response-level alignment in Figure~\ref{fig:og}a requires both the cue and its direction to agree with the recorded performance. A contradicted necessary component yields nonalignment; an unstated component or insufficient evidence is coded separately. Timing and outcome judgments are reported separately in Figure~\ref{fig:og}b. In particular, an observed outcome does not verify the proposed cause. Structural validity and observational alignment have different role denominators because one concerns a sufficiently specified proposition and the other concerns whether a stated element agrees with evidence. Policy rankings are not ground truth for the human recordings.

\textbf{Results.}
Structured human explanations are aligned in 99/128 cases, versus 85/128 unstructured cases: a 10.9-point difference (95\% CI $[0.8,21.1]$; exact $p=.008$). Of the remaining human responses, 55 are contradicted and 17 unstructured responses omit a required cue or direction. Among accounts stating both, alignment is 99/128 versus 85/111, a 0.8-point difference (95\% CI $[-9.3,10.6]$; $p=.863$). Across stated roles, human alignment is 219/247 for cue, 186/243 for direction, 165/197 for timing and 231/232 for outcome. One hundred thirty human answers are both complete and aligned; 37 of the 167 complete human answers lack confirmed alignment.

Of 192 VLM answers, 86 are observationally aligned, 36 contradicted, 69 insufficiently supported by available evidence and one lacks a necessary stated role. Across stated roles, VLM alignment is 181/192 for cue, 87/191 for direction, 168/182 for timing and 98/190 for outcome. Sixty-six VLM answers are both complete and aligned; 65 of the 131 complete VLM answers lack confirmed alignment. Confirmed alignment is 20/64 for performance-only, 39/64 for policy-informed and 27/64 for literature-informed input. The policy-structured cell has the highest descriptive count, 23/32.

We also examined whether observers' task proficiency, measured as their mean count over the three baseline trials (\S\ref{subsec:externalization-overview}), was associated with completeness and observational alignment. This exploratory analysis adjusts for format and performance pair with participant-clustered intervals. Per SD of proficiency, the estimated differences are 1.12 percentage points in completeness (95\% CI $[-4.88,7.11]$), $-2.34$ in alignment ($[-8.20,3.53]$), and $-1.17$ in alignment among answers stating a factor and direction ($[-7.62,5.28]$). All three intervals include zero (Appendix~\ref{app:proficiency}).

\textbf{Interpretation.}
The human results distinguish alignment yield from alignment among assessable accounts: the human structure difference mainly concerns articulating assessable relations rather than improving alignment once those roles are stated. In VLM answers, recognizing a candidate feature is much more frequent than correctly specifying its comparative direction. Policy information coincides with more grounded explanations in this fixed panel, while its lower completeness shows that providing relevant candidates and articulating a full explanation are distinct tasks.

Two human examples clarify why completeness and accuracy are evaluated separately. P27 (unstructured, pair05) wrote, \textit{``The ball moved too close to the participant and went beyond the paddle's range of motion.''} The explanation lacked a temporal anchor but its stated ball-position difference was supported in the annotated failure interval. P25 (unstructured, pair06) provided a complete explanation, \textit{``The ball hit the wrist rather than the paddle, causing failure''}, whose stated relation did not match the recording. The first account illustrates an observed but incompletely articulated relation; the second illustrates a fully articulated claim that requires correction after observation. Neither structure nor observed alignment alone establishes its modeled consequence.

\subsection{Counterfactual Intervention}
\label{subsec:interventional-support}
Structural completeness establishes whether an explanation articulates a usable relation, while observational accuracy assesses whether its factor and directional difference agree with the recorded performance. Neither establishes whether the factor is functionally consequential. Following counterfactual approaches to explanation~\cite{atrey2020exploratory,madumal2020explainable}, we test whether changing the articulated factor in a physical model produces the predicted consequence.

\textbf{Criterion and analysis.}
We carry forward the 130 human and 66 VLM explanations that satisfy both criteria, corresponding to the supported complete responses in Figure~\ref{fig:og}a. The three-dimensional paddle--ball simulator replays reconstructed paddle motion and computes ball flight and rebound from geometric contact detection, gravity and an effective impact-response model. For each explanation, a baseline reproduces the ball state and paddle motion around the implicated event or interval. A paired counterfactual changes the stated factor opposite to its failure-associated difference, holding other modeled inputs fixed. Factor-specific operators change paddle velocity, orientation or position, or the incoming ball state when that is the claimed factor. We record the realized physical change and evaluate the predicted consequence at the specified event $\tau$ or interval $W$. Direct instantiations, explicit kinematic mappings and exploratory proxies are distinguished in the analysis records.

We applied the same directional-effect criterion to each evaluated comparison, irrespective of explanation source or elicitation format. A comparison was \emph{supportive} when its modeled consequence changed beyond the endpoint-specific tolerance in the predicted direction, and \emph{unsupportive} when an evaluable consequence showed no detectable effect or changed in the opposing direction. An intervention was \emph{limited} when the factor or consequence could not be adequately evaluated, including a missing modeled interaction or a baseline that did not reproduce the source opportunity. A supported component can concern a local consequence rather than recovery of the entire rally. Human and VLM explanations share one response-level aggregation rule: a response is supportive when at least one prespecified outcome component under at least one recorded interpretation changes in the predicted direction, unsupportive when it has evaluable components but none does, and limited otherwise. Appendix~\ref{app:intervention-uncertainty} specifies how the evaluated consequences and interpretations determine these dispositions.

\begin{figure*}[tb]\centering
\includegraphics[width=\linewidth]{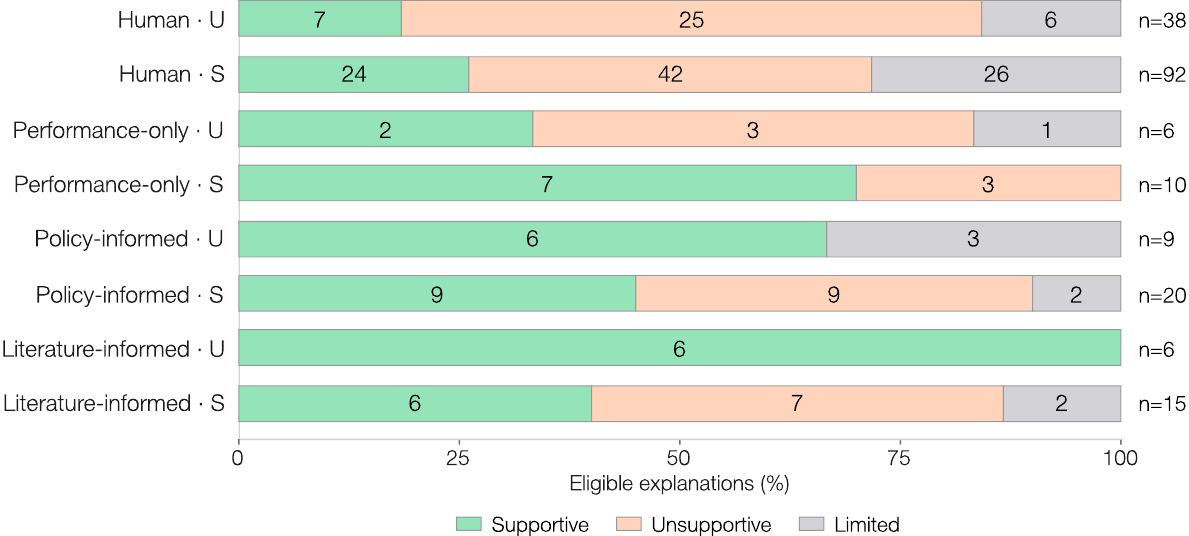}
\caption{Counterfactual intervention dispositions for structurally complete, observationally accurate explanations: 130 human and 66 VLM responses. Percentages use the eligible denominator within each condition. Supportive denotes a predicted modeled effect; unsupportive combines opposing and no-detectable-effect outcomes; limited denotes an unevaluable test. Human and VLM responses use the same response-level aggregation, as described in Appendix~\ref{app:intervention-uncertainty}. The VLM totals are 36 supportive, 22 unsupportive and eight limited.}
\Description{Supportive, unsupportive and limited counts are human U 7/25/6 and S 24/42/26; performance-only U 2/3/1 and S 7/3/0; policy-informed U 6/0/3 and S 9/9/2; literature-informed U 6/0/0 and S 6/7/2.}
\label{fig:is-conditions}\end{figure*}

\textbf{Results.}
The human conditions yield 7/25/6 supportive, unsupportive and limited dispositions in U and 24/42/26 in S (Figure~\ref{fig:is-conditions}). The 66 VLM explanations yield 36 supportive, 22 unsupportive and eight limited dispositions. Performance-only input yields 2/3/1 in U and 7/3/0 in S; policy-informed input yields 6/0/3 and 9/9/2; literature-informed input yields 6/0/0 and 6/7/2. Counts include direct, mapped and exploratory tests. Supportive yield among all generated VLM answers is 15/64 for policy-informed input, compared with 9/64 for performance-only and 12/64 for literature-informed input. Policy-informed structured input has the largest descriptive yield, 9/32 (28.1\%). Among intervention-eligible explanations, its support rate is 9/20 (45.0\%), compared with 7/10 for structured performance-only and 6/6 for unstructured literature input.

\textbf{Interpretation.}
Complete and accurate explanations did not uniformly survive counterfactual intervention. Because explanations can share a physical interaction and differ in what the simulator can instantiate, these are descriptive dispositions rather than independent estimates of causal validity. Several policy-informed explanations survived intervention, but the higher yield does not imply the highest conditional support rate or establish a structure-by-policy interaction. It shows that policy-derived information can contribute to explanations whose predicted consequences are supported by the model.

\begin{figure*}[tb]\centering
\includegraphics[width=\linewidth]{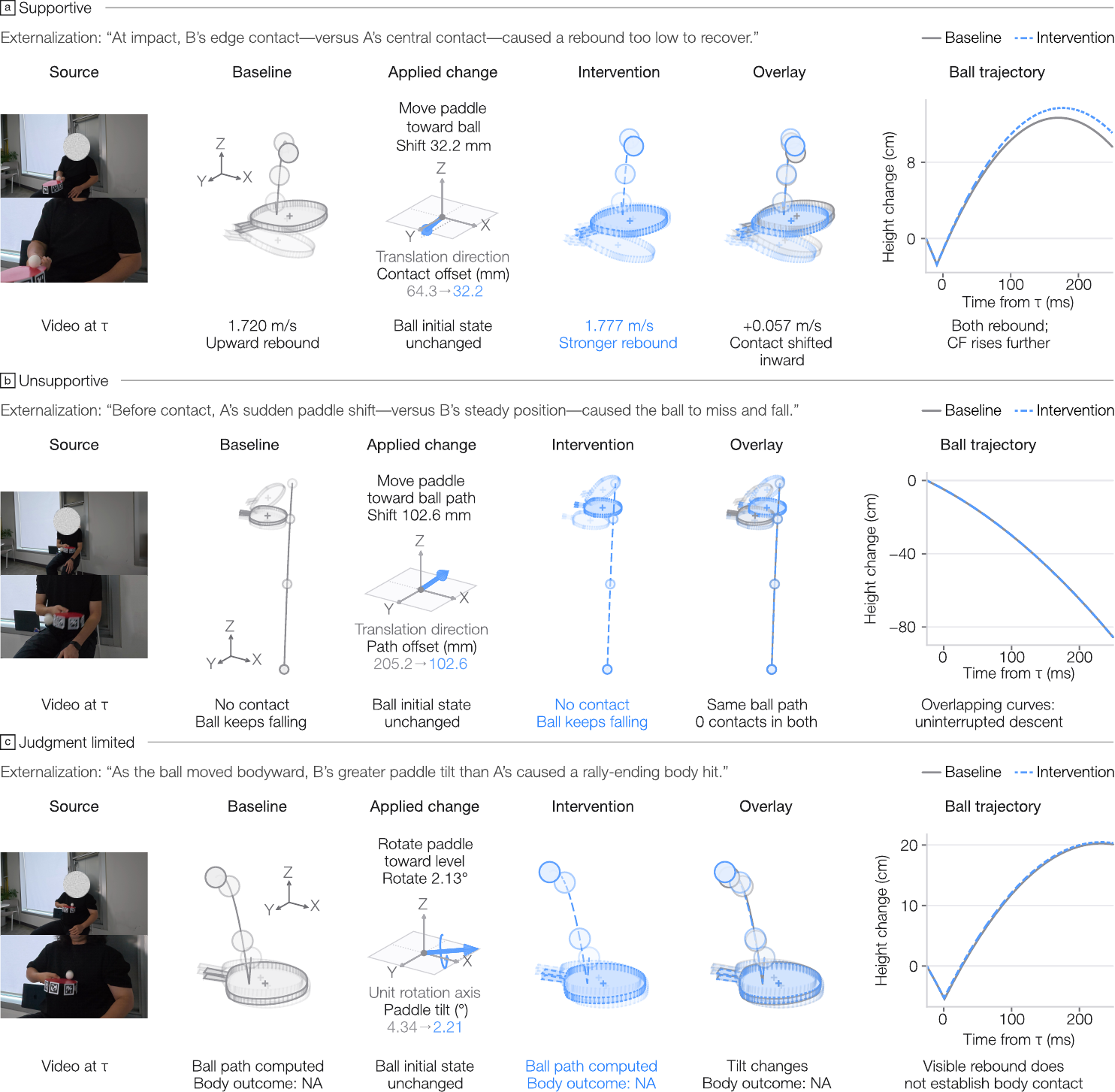}
\caption{Example interventions showing the source event, reconstructed baseline, applied change, counterfactual result and ball-height trajectory. (a) Supportive: reducing contact offset raises outgoing vertical speed. (b) Unsupportive: reducing path offset still produces no contact. (c) Limited: changing paddle tilt cannot evaluate body contact without a modeled body collider.}
\Description{Three examples show a supportive local rebound change, an unchanged missed contact, and a limitation due to a missing body-collision mechanism.}
\label{fig:is-sequences}\end{figure*}

Figure~\ref{fig:is-sequences} illustrates support, an unchanged outcome and a model limitation. Reducing contact offset from 64.3 to 32.2\,mm increases outgoing vertical ball speed from 1.720 to 1.777\,m/s, matching a claim that off-center contact caused a low rebound. Halving a paddle--ball path offset from 205.2 to 102.6\,mm still produces no contact. In the third example, reducing tilt from $4.34^\circ$ to $2.21^\circ$ cannot test a claimed body collision because the model lacks a body collider. Missing mechanisms are therefore distinguished from opposing or unchanged effects. Counterfactual intervention evaluates whether an articulated relation has a functional consequence beyond observational correspondence. Structured elicitation supports articulation, and policy evidence informs task-relevant content; intervention then tests the predicted consequence of changing that content's physical referent. The stages therefore address distinct questions about the same explanation.

\subsection{Simulation Fidelity and Sensitivity}
\label{subsec:model-uncertainty}
We assess the simulation through held-out prediction of observed rebounds and sensitivity of a fixed reference set of 30 unique direct intervention specifications. Each specification instantiates its factor without a kinematic proxy. This reference set tests the impact model and these particular physical edits; it is not the full set of VLM interventions in Figure~\ref{fig:is-conditions}. Appendix~\ref{app:intervention-uncertainty} gives the parameterization and perturbation magnitudes.

\textbf{Physical model fidelity.}
We evaluate outgoing ball velocity on 1,236 observed rebound events from five performers held out from the five used for fitting. Three-dimensional velocity error has median 0.258\,m/s, 90th percentile 0.474\,m/s and RMSE 0.312\,m/s. A performer-cluster bootstrap gives a 95\% RMSE interval of $[0.219,0.386]$\,m/s. This quantifies the impact law's predictive error on observed rebounds; the evaluation does not include missed contacts or whole-rally success. Intervention verdicts instead compare paired runs that share the reconstruction and model parameters, so the relevant uncertainty is how the paired difference responds to those shared inputs, which the following analyses examine.

\textbf{Contact-model sensitivity.}
Five alternative parameter fits, each omitting one fitting performer, vary the effective normal and tangential response together. All 30 direct-specification verdicts remain unchanged across these fits, giving 150 consistent paired comparisons. These outcomes are stable under the tested fitting-sample variation, conditional on the model form and recorded interactions.

\textbf{Reconstruction sensitivity.}
Ten one-at-a-time perturbations per specification vary reconstructed ball position and velocity, paddle position and orientation, and paddle timing in both directions. Of 300 scenarios, 297 meet the validity and factor-realization checks: 151 are supportive, 138 show no detectable effect and eight oppose the prediction. Three timing scenarios fail to realize the requested change and remain ineligible. Twenty-three specifications retain their nominal verdict under all ten perturbations; eleven remain supportive throughout. Reconstruction variation can therefore change a verdict even when the tested parameter variation does not, mostly through one-frame shifts in paddle timing. These finite scenarios characterize sensitivity for the 30 direct specifications, without establishing joint uncertainty coverage or stability of other mapped and sequence-level interventions.
\section{Scope, Limitations, and Future Work}
\label{sec:limitations}
\subsection{Scope of the Policy Evidence}
The common ranking concerns one embodiment, one contact model, the observed operating range and a one-cycle vertical outcome. All six policies share four-joint arm actuation, coupling orientation and configuration. Low loading does not show that a variable can never matter. The ranking reflects closed-loop associations rather than identified causal effects~\cite{hernan2020causal}; metric and coordinate choices can change the ranking~\cite{sternad2010coordinate,muller2004decomposition}. Variance-based sensitivity uses the fitted outcome direction and is not independent validation. Normal velocity's bootstrap retention and top-two sensitivity make its priority less stable than deceleration's. Six policies from one algorithm cover only part of the solutions reinforcement learning can reach~\cite{henderson2018deep,agarwal2021deep}. Testing across embodiments and physical systems remains a future step~\cite{zhao2020sim}.

\subsection{Policy Evidence and Human Knowledge}
A relation prioritized by a policy does not establish that people regulate, perceive or know it. Human bouncing combines visual and haptic information~\cite{sternad2001bouncing,siegler2010passive}, and competent behavior reflects the bounds of the agent~\cite{lewis2014computational}. Our observers explain other people's performances. Their preliminary bouncing counts measure task proficiency, but its exploratory associations with explanation quality include either sign (Appendix~\ref{app:proficiency}). Observers were not recruited for expertise, so this analysis does not substitute for explanations from skilled performers or coaches. Applying the same elicitation and evaluation to such experts is a direct next step: it would show whether expertise changes which relations are articulated and how well they agree with execution evidence. We did not identify the source performers' internal knowledge or test learning from the resulting cues. Such evidence would require performers' own incident-based reports and a learning study~\cite{klein1989critical,crandall2006working}.

\subsection{Limits of the Explanation Study}
The source recordings and fixed four-model panel limit generalization. The initial visual pass covers the full temporal range and camera views, but sequential notes, reduced resolution and a 60-frame replay differ from interactive human viewing. Models may still misidentify the failed side or confuse an outcome with a cause~\cite{chow2025physbench}.

Structural labels were assigned by the first author, and the independent check covers a balanced subset of responses. Because the second coder applied a stricter validity threshold, absolute completeness counts depend on where that threshold is set, whereas the direction of the format comparison held under both coders' labels. Observational judgments carry their own uncertainty: 69 VLM answers lack sufficient evidence for a necessary component, and assigning either alignment status to all of them bounds the alignment difference between the policy and literature packages from $-18.8$ to $46.9$ percentage points. Between-package comparisons are therefore descriptive.

Intervention evidence is conditional on the reconstructed physical model, which omits aspects of human performance, including latent spin and body contact. A supported modeled consequence does not establish real-world causal validity or recovery of the complete performance. The direct-specification sensitivity checks do not validate all mapped or interval-level claims, and shared physical events make response counts dependent. Whether communicating the supported relations improves learning also remains open: frequent feedback and explicit rules can affect skill acquisition~\cite{salmoni1984knowledge,sigrist2013augmented,masters1992knowledge}.

\section{Discussion}
\label{sec:discussion}
\subsection{From Introspection to Instrumented Explanation}
The three evaluation stages diverged. Of 131 complete VLM explanations, 65 lacked confirmed observational alignment; 36 of the 66 complete and aligned explanations received model-conditioned support under the intervention criterion. A well-formed explanation can therefore disagree with observation, and an observed contrast can fail to predict a changed consequence. This echoes the distinction between plausible and faithful explanations~\cite{jacovi2020faithfulness,hase2020evaluating} and the limits of verbal reports about underlying processes~\cite{nisbett1977telling}. Incident-based elicitation and timelines help recover omitted cues~\cite{klein1989critical,hoffman1998critical,crandall2006working}, while observation and intervention evaluate what the resulting account claims. The three stages make an explanation inspectable as an articulated relation, an observed contrast and a model-conditioned functional prediction~\cite{atrey2020exploratory,madumal2020explainable}.

\subsection{Structure and Task Knowledge Solve Different Problems}
Structure yields more complete human explanations (118/128 versus 49/128) and VLM explanations (75/96 versus 56/96). A reporting scaffold helps articulate when a factor matters and how it relates to an outcome. The policy package has a different profile: it yields fewer complete VLM accounts (40/64) than performance-only (46/64) or literature (45/64), but more observationally aligned accounts (39/64 versus 20/64 and 27/64). Naming a relevant cue is also more common than accurately specifying its comparative direction. Policy-derived information can thus inform where to inspect, while structure supports how to express the relation. This distinction echoes expertise research on attending to task-relevant cues~\cite{mann2007perceptual} and representing problems through underlying principles rather than surface features~\cite{chi1981categorization}.

The distinction continues into intervention. Policy input yields the most supported answers overall (15/64) but not the highest support rate among eligible explanations (\S\ref{subsec:interventional-support}). Its contribution therefore lies in producing more grounded, testable accounts rather than in an established advantage once a claim reaches the physical test. The literature condition supplies a substantive comparator: useful task knowledge need not come only from learned policies.

We supplied policy information to VLMs to examine the translation of task evidence into explanations under a crossed source/format design. Human observers provided a reference for unaided articulation. This separation supports a workflow in which candidate relations are tested before being presented as instructions. It does not assume that supplying explicit rules directly to a skilled performer is beneficial~\cite{masters1992knowledge}.

\subsection{Robot Policies as Epistemic Instruments, Not Models of Human Expertise}
The policy was useful not because it resembles a human performer, but because it can be run repeatedly, logged completely, and compared across independent solutions. Replication was essential, as deep RL solutions vary across seeds~\cite{henderson2018deep, agarwal2021deep} and candidate priority must be checked across policies and metrics. The stable paddle-deceleration association also matches human bouncing research, in which performers decelerate the paddle at impact to exploit passive stability~\cite{sternad2001bouncing, deRugy2003PassiveStability}. This convergence reflects shared task dynamics rather than shared cognition, consistent with accounts in which competent behavior reflects both task structure and agent bounds~\cite{lewis2014computational}. Robot learning has likewise sought task-level representations that transfer across embodiments~\cite{zakka2022xirl, xu2023xskill}. Policies thus complement human explanation: they generate testable hypotheses about what matters, and human performance tests whether they hold.
 
\subsection{Implications for HCI Embodied Skill-Learning Systems}
Most skill-learning systems begin with a cue selected in advance and focus on delivering it~\cite{sigrist2013augmented, anderson2013youmove, sodhi2012lightguide, tang2015physioathome}. Our findings position candidate selection as an upstream design problem: identify candidate relations from execution, externalize them, ground them in recorded performance, validate them under intervention, and only then communicate them. Skipping validation risks delivering cues that are articulate and visible but inconsequential. How a validated cue is delivered also matters: frequent augmented feedback can degrade learning~\cite{salmoni1984knowledge}, and explicit attention to proceduralized control can disrupt performance~\cite{masters1992knowledge, beilock2001fragility}. Validated relations may therefore guide what an interface emphasizes, for example in simplified demonstrations or in-situ guidance~\cite{han2026make, xu2026weldar}, rather than be verbalized to the learner in full. Policy-informed VLMs offer one translation layer for this pipeline, provided their outputs are treated as candidates to be grounded rather than as instruction.

\section{Conclusion}
Embodied skills often involve relations that are easier to enact than to articulate. We used independently trained humanoid policies as instrumented probes of paddle--ball bouncing, comparing candidate relations with a common outcome-loading score and complementary control diagnostics. We then evaluated human and VLM explanations for structural completeness, observational accuracy and counterfactual intervention. Structured elicitation yields more complete explanations, while policy-derived information is associated with more observationally grounded VLM accounts in our fixed model panel, without improving completeness. Some of those accounts also receive model-conditioned functional support. These findings support a two-stage approach to embodied-skill explanation: identify and validate candidate relations, then determine how to communicate them. Learned robot policies provide a source of execution evidence for the first stage.

\section*{Disclosure of Generative AI Use}
The authors used generative AI tools~(GPT-6 Astra and Claude Opus 5) to assist in drafting and editing portions of the text and in generating the illustrations in Figure~\ref{fig:teaser}. The authors directed the use of these tools, critically reviewed and revised all generated content, and took full responsibility for the final manuscript.

\bibliographystyle{ACM-Reference-Format}
\bibliography{main}

@book{polanyi1966tacit,
  author    = {Polanyi, Michael},
  title     = {The Tacit Dimension},
  publisher = {Doubleday},
  address   = {Garden City, NY},
  year      = {1966}
}

@article{nonaka1994dynamic,
  author  = {Nonaka, Ikujiro},
  title   = {A Dynamic Theory of Organizational Knowledge Creation},
  journal = {Organization Science},
  volume  = {5},
  number  = {1},
  pages   = {14--37},
  year    = {1994},
  publisher = {INFORMS}
}

@book{bernstein1967coordination,
  author    = {Bernstein, Nikolai A.},
  title     = {The Co-ordination and Regulation of Movements},
  publisher = {Pergamon Press},
  address   = {Oxford},
  year      = {1967}
}

@article{scholz1999uncontrolled,
  author  = {Scholz, John P. and Sch{\"o}ner, Gregor},
  title   = {The uncontrolled manifold concept: identifying control variables for a functional task},
  journal = {Experimental Brain Research},
  volume  = {126},
  number  = {3},
  pages   = {289--306},
  year    = {1999},
  publisher = {Springer}
}

@article{latash2002motor,
  author  = {Latash, Mark L. and Scholz, John P. and Sch{\"o}ner, Gregor},
  title   = {Motor Control Strategies Revealed in the Structure of Motor Variability},
  journal = {Exercise and Sport Sciences Reviews},
  volume  = {30},
  number  = {1},
  pages   = {26--31},
  year    = {2002},
  publisher = {Lippincott Williams \& Wilkins}
}

@article{todorov2002optimal,
  author  = {Todorov, Emanuel and Jordan, Michael I.},
  title   = {Optimal feedback control as a theory of motor coordination},
  journal = {Nature Neuroscience},
  volume  = {5},
  number  = {11},
  pages   = {1226--1235},
  year    = {2002},
  publisher = {Nature Publishing Group}
}

@article{muller2004decomposition,
  author  = {M{\"u}ller, Hermann and Sternad, Dagmar},
  title   = {Decomposition of variability in the execution of goal-oriented tasks: Three components of skill improvement},
  journal = {Journal of Experimental Psychology: Human Perception and Performance},
  volume  = {30},
  number  = {1},
  pages   = {212--233},
  year    = {2004},
  publisher = {American Psychological Association}
}

@article{nisbett1977telling,
  author  = {Nisbett, Richard E. and Wilson, Timothy D.},
  title   = {Telling more than we can know: Verbal reports on mental processes},
  journal = {Psychological Review},
  volume  = {84},
  number  = {3},
  pages   = {231--259},
  year    = {1977},
  publisher = {American Psychological Association}
}

@article{masters1992knowledge,
  author  = {Masters, R. S. W.},
  title   = {Knowledge, knerves and know-how: The role of explicit versus implicit knowledge in the breakdown of a complex motor skill under pressure},
  journal = {British Journal of Psychology},
  volume  = {83},
  number  = {3},
  pages   = {343--358},
  year    = {1992},
  publisher = {Wiley}
}

@article{beilock2001fragility,
  author  = {Beilock, Sian L. and Carr, Thomas H.},
  title   = {On the fragility of skilled performance: What governs choking under pressure?},
  journal = {Journal of Experimental Psychology: General},
  volume  = {130},
  number  = {4},
  pages   = {701--725},
  year    = {2001},
  publisher = {American Psychological Association}
}

@article{flegal2008overthinking,
  author  = {Flegal, Kristin E. and Anderson, Michael C.},
  title   = {Overthinking skilled motor performance: Or why those who teach can't do},
  journal = {Psychonomic Bulletin \& Review},
  volume  = {15},
  number  = {5},
  pages   = {927--932},
  year    = {2008},
  publisher = {Springer}
}

@article{klein1989critical,
  author  = {Klein, Gary A. and Calderwood, Roberta and MacGregor, Donald},
  title   = {Critical decision method for eliciting knowledge},
  journal = {IEEE Transactions on Systems, Man, and Cybernetics},
  volume  = {19},
  number  = {3},
  pages   = {462--472},
  year    = {1989},
  publisher = {IEEE}
}

@article{hoffman1998critical,
  author  = {Hoffman, Robert R. and Crandall, Beth and Shadbolt, Nigel},
  title   = {Use of the critical decision method to elicit expert knowledge: A case study in the methodology of cognitive task analysis},
  journal = {Human Factors},
  volume  = {40},
  number  = {2},
  pages   = {254--276},
  year    = {1998},
  publisher = {SAGE Publications}
}

@book{crandall2006working,
  author    = {Crandall, Beth and Klein, Gary and Hoffman, Robert R.},
  title     = {Working Minds: A Practitioner's Guide to Cognitive Task Analysis},
  publisher = {MIT Press},
  address   = {Cambridge, MA},
  year      = {2006}
}

@article{ericsson1980verbal,
  author  = {Ericsson, K. Anders and Simon, Herbert A.},
  title   = {Verbal reports as data},
  journal = {Psychological Review},
  volume  = {87},
  number  = {3},
  pages   = {215--251},
  year    = {1980},
  publisher = {American Psychological Association}
}

@book{ericsson1993protocol,
  author    = {Ericsson, K. Anders and Simon, Herbert A.},
  title     = {Protocol Analysis: Verbal Reports as Data},
  edition   = {Revised},
  publisher = {MIT Press},
  address   = {Cambridge, MA},
  year      = {1993}
}

@article{chi1994eliciting,
  author  = {Chi, Michelene T. H. and de Leeuw, Nicholas and Chiu, Mei-Hung and LaVancher, Christian},
  title   = {Eliciting self-explanations improves understanding},
  journal = {Cognitive Science},
  volume  = {18},
  number  = {3},
  pages   = {439--477},
  year    = {1994},
  publisher = {Wiley}
}

@article{sigrist2013augmented,
  author  = {Sigrist, Roland and Rauter, Georg and Riener, Robert and Wolf, Peter},
  title   = {Augmented visual, auditory, haptic, and multimodal feedback in motor learning: A review},
  journal = {Psychonomic Bulletin \& Review},
  volume  = {20},
  number  = {1},
  pages   = {21--53},
  year    = {2013},
  publisher = {Springer}
}

@inproceedings{anderson2013youmove,
  author    = {Anderson, Fraser and Grossman, Tovi and Matejka, Justin and Fitzmaurice, George},
  title     = {{YouMove}: Enhancing movement training with an augmented reality mirror},
  booktitle = {Proceedings of the 26th Annual ACM Symposium on User Interface Software and Technology (UIST '13)},
  pages     = {311--320},
  year      = {2013},
  publisher = {ACM},
  doi       = {10.1145/2501988.2502045}
}

@article{riviere2019capturing,
  author  = {Rivi{\`e}re, Jean-Philippe and Fdili Alaoui, Sarah and Caramiaux, Baptiste and Mackay, Wendy E.},
  title   = {Capturing Movement Decomposition to Support Learning and Teaching in Contemporary Dance},
  journal = {Proceedings of the ACM on Human-Computer Interaction},
  volume  = {3},
  number  = {CSCW},
  articleno = {86},
  year    = {2019},
  publisher = {ACM},
  doi     = {10.1145/3359188}
}

@inproceedings{sodhi2012lightguide,
  author    = {Sodhi, Rajinder and Benko, Hrvoje and Wilson, Andrew},
  title     = {{LightGuide}: Projected visualizations for hand movement guidance},
  booktitle = {Proceedings of the SIGCHI Conference on Human Factors in Computing Systems (CHI '12)},
  pages     = {179--188},
  year      = {2012},
  publisher = {ACM},
  doi       = {10.1145/2207676.2207702}
}

@inproceedings{tang2015physioathome,
  author    = {Tang, Richard and Yang, Xing-Dong and Bateman, Scott and Jorge, Joaquim and Tang, Anthony},
  title     = {{Physio@Home}: Exploring visual guidance and feedback techniques for physiotherapy exercises},
  booktitle = {Proceedings of the 33rd Annual ACM Conference on Human Factors in Computing Systems (CHI '15)},
  pages     = {4123--4132},
  year      = {2015},
  publisher = {ACM},
  doi       = {10.1145/2702123.2702401}
}

@inproceedings{elvitigala2021gymsoles,
  author    = {Elvitigala, Don Samitha and Matthies, Denys J. C. and Weerasinghe, Chamod and Nanayakkara, Suranga},
  title     = {{GymSoles++}: Combining {Google Glass} with smart insoles to improve body posture when performing squats},
  booktitle = {Proceedings of the 14th PErvasive Technologies Related to Assistive Environments Conference (PETRA '21)},
  pages     = {48--54},
  year      = {2021},
  publisher = {ACM},
  doi       = {10.1145/3453892.3453898}
}

@article{berentsen2021mtbalance,
  author  = {Berentsen, Mark J. and Bentvelzen, Marit and Wo{\'z}niak, Pawe{\l} W.},
  title   = {{MTBalance}: Assisting Novice Mountain Bikers with Real-Time Proprioceptive Feedback},
  journal = {Proceedings of the ACM on Human-Computer Interaction},
  volume  = {5},
  number  = {ISS},
  articleno = {494},
  year    = {2021},
  publisher = {ACM},
  doi     = {10.1145/3488551}
}

@inproceedings{perrault2020pose,
  title={Pose Estimation for Facilitating Movement Learning from Online Videos},
  author={Perrault, Simon T and Tharatipyakul, Atima and Choo, Kenny Tsu Wei},
  booktitle={Proceedings of the International Conference on Advanced Visual Interfaces},
  year={2020}
}

@book{sutton2018reinforcement,
  author    = {Sutton, Richard S. and Barto, Andrew G.},
  title     = {Reinforcement Learning: An Introduction},
  edition   = {2nd},
  publisher = {MIT Press},
  address   = {Cambridge, MA},
  year      = {2018}
}

@inproceedings{henderson2018deep,
  author    = {Henderson, Peter and Islam, Riashat and Bachman, Philip and Pineau, Joelle and Precup, Doina and Meger, David},
  title     = {Deep Reinforcement Learning That Matters},
  booktitle = {Proceedings of the 32nd AAAI Conference on Artificial Intelligence (AAAI '18)},
  volume    = {32},
  number    = {1},
  year      = {2018},
  publisher = {AAAI Press},
  doi       = {10.1609/aaai.v32i1.11694}
}

@inproceedings{agarwal2021deep,
  author    = {Agarwal, Rishabh and Schwarzer, Max and Castro, Pablo Samuel and Courville, Aaron C. and Bellemare, Marc G.},
  title     = {Deep Reinforcement Learning at the Edge of the Statistical Precipice},
  booktitle = {Advances in Neural Information Processing Systems 34 (NeurIPS 2021)},
  year      = {2021},
  publisher = {Curran Associates}
}

@article{peng2018deepmimic,
  author    = {Peng, Xue Bin and Abbeel, Pieter and Levine, Sergey and van de Panne, Michiel},
  title     = {{DeepMimic}: Example-guided deep reinforcement learning of physics-based character skills},
  journal   = {ACM Transactions on Graphics},
  volume    = {37},
  number    = {4},
  articleno = {143},
  year      = {2018},
  publisher = {ACM},
  note      = {Proceedings of SIGGRAPH 2018},
  doi       = {10.1145/3197517.3201311}
}

@article{schaal1996one,
  title={One-handed juggling: A dynamical approach to a rhythmic movement task},
  author={Schaal, Stefan and Atkeson, Christopher G and Sternad, Dagmar},
  journal={Journal of Motor Behavior},
  volume={28},
  number={2},
  pages={165--183},
  year={1996},
  publisher={Taylor \& Francis}
}

@article{sternad2001bouncing,
  author  = {Sternad, Dagmar and Duarte, Marcos and Katsumata, Hiromu and Schaal, Stefan},
  title   = {Bouncing a ball: Tuning into dynamic stability},
  journal = {Journal of Experimental Psychology: Human Perception and Performance},
  volume  = {27},
  number  = {5},
  pages   = {1163--1184},
  year    = {2001},
  publisher = {American Psychological Association}
}

@article{deRugy2003PassiveStability,
  author  = {de Rugy, Aymar and Wei, Kunlin and M{\"u}ller, Hermann and Sternad, Dagmar},
  title   = {Actively tracking `passive' stability in a ball bouncing task},
  journal = {Brain Research},
  volume  = {982},
  number  = {1},
  pages   = {64--78},
  year    = {2003},
  publisher = {Elsevier}
}

@article{dijkstra2004dialogue,
  author  = {Dijkstra, Tjeerd M. H. and Katsumata, Hiromu and de Rugy, Aymar and Sternad, Dagmar},
  title   = {The dialogue between data and model: Passive stability and relaxation behavior in a ball bouncing task},
  journal = {Nonlinear Studies},
  volume  = {11},
  number  = {3},
  pages   = {319--344},
  year    = {2004}
}

@article{wei2007passive,
  author  = {Wei, Kunlin and Dijkstra, Tjeerd M. H. and Sternad, Dagmar},
  title   = {Passive stability and active control in a rhythmic task},
  journal = {Journal of Neurophysiology},
  volume  = {98},
  number  = {5},
  pages   = {2633--2646},
  year    = {2007},
  publisher = {American Physiological Society}
}

@article{ronsse2010optimal,
  author  = {Ronsse, Renaud and Wei, Kunlin and Sternad, Dagmar},
  title   = {Optimal control of a hybrid rhythmic-discrete task: The bouncing ball revisited},
  journal = {Journal of Neurophysiology},
  volume  = {103},
  number  = {5},
  pages   = {2482--2493},
  year    = {2010},
  publisher = {American Physiological Society}
}

@article{ronsse2010bouncingBetween,
  author  = {Ronsse, Renaud and Sternad, Dagmar},
  title   = {Bouncing between Model and Data: Stability, Passivity, and Optimality in Hybrid Dynamics},
  journal = {Journal of Motor Behavior},
  volume  = {42},
  number  = {6},
  pages   = {389--399},
  year    = {2010},
  publisher = {Taylor \& Francis}
}

@article{siegler2010passive,
  author  = {Siegler, Isabelle A. and Bardy, Beno{\^i}t G. and Warren, William H.},
  title   = {Passive vs. active control of rhythmic ball bouncing: The role of visual information},
  journal = {Journal of Experimental Psychology: Human Perception and Performance},
  volume  = {36},
  number  = {3},
  pages   = {729--750},
  year    = {2010},
  publisher = {American Psychological Association}
}

@article{lewis2014computational,
  author  = {Lewis, Richard L. and Howes, Andrew and Singh, Satinder},
  title   = {Computational Rationality: Linking Mechanism and Behavior Through Bounded Utility Maximization},
  journal = {Topics in Cognitive Science},
  volume  = {6},
  number  = {2},
  pages   = {279--311},
  year    = {2014},
  publisher = {Wiley}
}

@inproceedings{atrey2020exploratory,
  author    = {Atrey, Akanksha and Clary, Kaleigh and Jensen, David},
  title     = {Exploratory Not Explanatory: Counterfactual Analysis of Saliency Maps for Deep Reinforcement Learning},
  booktitle = {International Conference on Learning Representations (ICLR)},
  year      = {2020}
}

@inproceedings{jacovi2020faithfulness,
  author    = {Jacovi, Alon and Goldberg, Yoav},
  title     = {Towards Faithfully Interpretable {NLP} Systems: How Should We Define and Evaluate Faithfulness?},
  booktitle = {Proceedings of the 58th Annual Meeting of the Association for Computational Linguistics (ACL)},
  pages     = {4198--4205},
  year      = {2020},
  publisher = {Association for Computational Linguistics},
  doi       = {10.18653/v1/2020.acl-main.386}
}

@inproceedings{hase2020evaluating,
  author    = {Hase, Peter and Bansal, Mohit},
  title     = {Evaluating Explainable {AI}: Which Algorithmic Explanations Help Users Predict Model Behavior?},
  booktitle = {Proceedings of the 58th Annual Meeting of the Association for Computational Linguistics (ACL)},
  pages     = {5540--5552},
  year      = {2020},
  publisher = {Association for Computational Linguistics},
  doi       = {10.18653/v1/2020.acl-main.491}
}

@inproceedings{deyoung2020eraser,
  author    = {DeYoung, Jay and Jain, Sarthak and Rajani, Nazneen Fatema and Lehman, Eric and Xiong, Caiming and Socher, Richard and Wallace, Byron C.},
  title     = {{ERASER}: A Benchmark to Evaluate Rationalized {NLP} Models},
  booktitle = {Proceedings of the 58th Annual Meeting of the Association for Computational Linguistics (ACL)},
  pages     = {4443--4458},
  year      = {2020},
  publisher = {Association for Computational Linguistics},
  doi       = {10.18653/v1/2020.acl-main.408}
}

@article{miller2019explanation,
  author  = {Miller, Tim},
  title   = {Explanation in artificial intelligence: Insights from the social sciences},
  journal = {Artificial Intelligence},
  volume  = {267},
  pages   = {1--38},
  year    = {2019},
  publisher = {Elsevier}
}

@inproceedings{chow2025physbench,
  author    = {Chow, Wei and Mao, Jiageng and Li, Boyi and Seita, Daniel and Guizilini, Vitor and Wang, Yue},
  title     = {{PhysBench}: Benchmarking and Enhancing Vision-Language Models for Physical World Understanding},
  booktitle = {International Conference on Learning Representations (ICLR)},
  year      = {2025},
  note      = {arXiv:2501.16411}
}

@article{schulman2017ppo,
  author  = {Schulman, John and Wolski, Filip and Dhariwal, Prafulla and Radford, Alec and Klimov, Oleg},
  title   = {Proximal Policy Optimization Algorithms},
  journal = {arXiv preprint arXiv:1707.06347},
  year    = {2017}
}

@inproceedings{rudin2022learning,
  author    = {Rudin, Nikita and Hoeller, David and Reist, Philipp and Hutter, Marco},
  title     = {Learning to Walk in Minutes Using Massively Parallel Deep Reinforcement Learning},
  booktitle = {Proceedings of the 5th Conference on Robot Learning},
  series    = {Proceedings of Machine Learning Research},
  volume    = {164},
  pages     = {91--100},
  publisher = {PMLR},
  year      = {2022}
}

@book{efron1993bootstrap,
  author    = {Efron, Bradley and Tibshirani, Robert J.},
  title     = {An Introduction to the Bootstrap},
  publisher = {Chapman \& Hall},
  address   = {New York, NY},
  year      = {1993}
}

@article{kaplan1958nonparametric,
  author  = {Kaplan, Edward L. and Meier, Paul},
  title   = {Nonparametric Estimation from Incomplete Observations},
  journal = {Journal of the American Statistical Association},
  volume  = {53},
  number  = {282},
  pages   = {457--481},
  year    = {1958}
}

@article{royston2013restricted,
  author  = {Royston, Patrick and Parmar, Mahesh K. B.},
  title   = {Restricted Mean Survival Time: An Alternative to the Hazard Ratio for the Design and Analysis of Randomized Trials with a Time-to-Event Outcome},
  journal = {BMC Medical Research Methodology},
  volume  = {13},
  pages   = {152},
  year    = {2013}
}

@book{hernan2020causal,
  author    = {Hern{\'a}n, Miguel A. and Robins, James M.},
  title     = {Causal Inference: What If},
  publisher = {Chapman \& Hall/CRC},
  address   = {Boca Raton, FL},
  year      = {2020}
}

@inproceedings{zakka2022xirl,
  author    = {Zakka, Kevin and Zeng, Andy and Florence, Pete and Tompson, Jonathan and Bohg, Jeannette and Dwibedi, Debidatta},
  title     = {{XIRL}: Cross-Embodiment Inverse Reinforcement Learning},
  booktitle = {Proceedings of the 5th Conference on Robot Learning},
  series    = {Proceedings of Machine Learning Research},
  volume    = {164},
  pages     = {537--546},
  publisher = {PMLR},
  year      = {2022}
}

@article{bai2025qwen3vl,
  author  = {Bai, Shuai and Cai, Yuxuan and Chen, Ruizhe and Chen, Keqin and Chen, Xionghui and Cheng, Zesen and others},
  title   = {{Qwen3-VL} Technical Report},
  journal = {arXiv preprint arXiv:2511.21631},
  year    = {2025}
}

@article{gemma2026technical,
  author  = {{Gemma Team}},
  title   = {{Gemma 4} Technical Report},
  journal = {arXiv preprint arXiv:2607.02770},
  year    = {2026}
}

@article{li2024llavanextinterleave,
  author  = {Li, Feng and Zhang, Renrui and Zhang, Hao and Zhang, Yuanhan and Li, Bo and Li, Wei and Ma, Zejun and Li, Chunyuan},
  title   = {{LLaVA-NeXT-Interleave}: Tackling Multi-Image, Video, and 3D in Large Multimodal Models},
  journal = {arXiv preprint arXiv:2407.07895},
  year    = {2024}
}

@article{zhang2025videollama3,
  author  = {Zhang, Boqiang and Li, Kehan and Cheng, Zesen and Hu, Zhiqiang and Yuan, Yuqian and Chen, Guanzheng and Leng, Sicong and Jiang, Yuming and Zhang, Hang and Li, Xin and Jin, Peng and Zhang, Wenqi and Wang, Fan and Bing, Lidong and Zhao, Deli},
  title   = {{VideoLLaMA 3}: Frontier Multimodal Foundation Models for Image and Video Understanding},
  journal = {arXiv preprint arXiv:2501.13106},
  year    = {2025}
}

@inproceedings{xu2023xskill,
  author    = {Xu, Mengda and Xu, Zhenjia and Chi, Cheng and Veloso, Manuela and Song, Shuran},
  title     = {{XSkill}: Cross Embodiment Skill Discovery},
  booktitle = {Proceedings of the 7th Conference on Robot Learning},
  series    = {Proceedings of Machine Learning Research},
  volume    = {229},
  pages     = {3536--3555},
  publisher = {PMLR},
  year      = {2023}
}

@article{garrido2014aruco,
  author  = {Garrido-Jurado, Sergio and Mu{\~n}oz-Salinas, Rafael and Madrid-Cuevas, Francisco J. and Mar{\'i}n-Jim{\'e}nez, Manuel J.},
  title   = {Automatic Generation and Detection of Highly Reliable Fiducial Markers under Occlusion},
  journal = {Pattern Recognition},
  volume  = {47},
  number  = {6},
  pages   = {2280--2292},
  year    = {2014},
  publisher = {Elsevier},
  doi     = {10.1016/j.patcog.2014.01.005}
}

@inproceedings{krogius2019flexible,
  author    = {Krogius, Maximilian and Haggenmiller, Acshi and Olson, Edwin},
  title     = {Flexible Layouts for Fiducial Tags},
  booktitle = {2019 IEEE/RSJ International Conference on Intelligent Robots and Systems (IROS)},
  pages     = {1898--1903},
  year      = {2019},
  publisher = {IEEE},
  doi       = {10.1109/IROS40897.2019.8967787}
}

@article{khirodkarsapiens2,
  title={Sapiens2},
  author={Khirodkar, Rawal and Wen, He and Martinez, Julieta and Dong, Yuan and Su, Zhaoen and Saito, Shunsuke},
  journal={arXiv preprint arXiv:2604.21681},
  year={2026}
}

@article{ravi2024sam2,
  title={SAM 2: Segment Anything in Images and Videos},
  author={Ravi, Nikhila and Gabeur, Valentin and Hu, Yuan-Ting and Hu, Ronghang and Ryali, Chaitanya and Ma, Tengyu and Khedr, Haitham and R{\"a}dle, Roman and Rolland, Chloe and Gustafson, Laura and Mintun, Eric and Pan, Junting and Alwala, Kalyan Vasudev and Carion, Nicolas and Wu, Chao-Yuan and Girshick, Ross and Doll{\'a}r, Piotr and Feichtenhofer, Christoph},
  journal={arXiv preprint arXiv:2408.00714},
  url={https://arxiv.org/abs/2408.00714},
  year={2024}
}

@article{lombrozo2006structure,
  title={The Structure and Function of Explanations},
  author={Lombrozo, Tania},
  journal={Trends in Cognitive Sciences},
  volume={10},
  number={10},
  pages={464--470},
  year={2006},
  publisher={Elsevier}
}

@article{chi1989self,
  title={Self-Explanations: How Students Study and Use Examples in Learning to Solve Problems},
  author={Chi, Michelene T. H. and Bassok, Miriam and Lewis, Matthew W. and Reimann, Peter and Glaser, Robert},
  journal={Cognitive Science},
  volume={13},
  number={2},
  pages={145--182},
  year={1989},
  publisher={Wiley}
}

@article{winkler2015multi,
  title={Multi-level block permutation},
  author={Winkler, Anderson M and Webster, Matthew A and Vidaurre, Diego and Nichols, Thomas E and Smith, Stephen M},
  journal={Neuroimage},
  volume={123},
  pages={253--268},
  year={2015},
  publisher={Elsevier}
}

@article{guss2016attentional,
  title={Attentional focus in classical ballet: a survey of professional dancers},
  author={Guss-West, Clare and Wulf, Gabriele},
  journal={Journal of Dance Medicine \& Science},
  volume={20},
  number={1},
  pages={23--29},
  year={2016},
  publisher={SAGE Publications Sage CA: Los Angeles, CA}
}

@article{han2026make,
  title={Make it Simple, Make it Dance: Dance Motion Simplification to Support Novices' Dance Learning},
  author={Han, Hyunyoung and Eynizada, Murad and Nghiem, Son Xuan and Yoon, Sang Ho},
  journal={arXiv preprint arXiv:2604.10490},
  year={2026}
}

@book{krasnow2015motor,
  title={Motor learning and control for dance: Principles and practices for performers and teachers},
  author={Krasnow, Donna and Wilmerding, Mary Virginia},
  year={2015},
  publisher={Human Kinetics}
}

@inproceedings{xu2026weldar,
  title={WELDAR: Augmenting Live Hands-On Training with In-Situ Guidance for Novice Learners},
  author={Xu, Chuhan and Sparingga Purnamasari, Lia and Chen, Zhenfang and Byrne, Daragh and El-Zanfaly, Dina},
  booktitle={Proceedings of the 2026 CHI Conference on Human Factors in Computing Systems},
  pages={1--26},
  year={2026}
}

@inproceedings{lin2024videollava,
  title     = {Video-LLaVA: Learning United Visual Representation by Alignment Before Projection},
  author    = {Lin, Bin and Ye, Yang and Zhu, Bin and Cui, Jiaxi and Ning, Munan and Jin, Peng and Yuan, Li},
  booktitle = {Proceedings of the 2024 Conference on Empirical Methods in Natural Language Processing},
  pages     = {5971--5984},
  year      = {2024},
  doi       = {10.18653/v1/2024.emnlp-main.342}
}

@inproceedings{nishida2022digitusync,
  title={DigituSync: A dual-user passive exoskeleton glove that adaptively shares hand gestures},
  author={Nishida, Jun and Tanaka, Yudai and Nith, Romain and Lopes, Pedro},
  booktitle={Proceedings of the 35th Annual ACM Symposium on User Interface Software and Technology},
  pages={1--12},
  year={2022}
}

@book{collins2010tacit,
  title     = {Tacit and Explicit Knowledge},
  author    = {Collins, Harry},
  year      = {2010},
  publisher = {University of Chicago Press},
  address   = {Chicago},
  doi       = {10.7208/chicago/9780226113821.001.0001}
}

@inproceedings{madumal2020explainable,
  title={Explainable reinforcement learning through a causal lens},
  author={Madumal, Prashan and Miller, Tim and Sonenberg, Liz and Vetere, Frank},
  booktitle={Proceedings of the AAAI conference on artificial intelligence},
  volume={34},
  number={03},
  pages={2493--2500},
  year={2020}
}

@article{chi1981categorization,
  title={Categorization and representation of physics problems by experts and novices},
  author={Chi, Michelene TH and Feltovich, Paul J and Glaser, Robert},
  journal={Cognitive science},
  volume={5},
  number={2},
  pages={121--152},
  year={1981},
  publisher={Elsevier}
}

@article{sternad2010coordinate,
  title={Coordinate dependence of variability analysis},
  author={Sternad, Dagmar and Park, Se-Woong and M{\"u}ller, Hermann and Hogan, Neville},
  journal={PLoS computational biology},
  volume={6},
  number={4},
  pages={e1000751},
  year={2010},
  publisher={Public Library of Science San Francisco, USA}
}

@inproceedings{zhao2020sim,
  title={Sim-to-real transfer in deep reinforcement learning for robotics: a survey},
  author={Zhao, Wenshuai and Queralta, Jorge Pe{\~n}a and Westerlund, Tomi},
  booktitle={2020 IEEE symposium series on computational intelligence (SSCI)},
  pages={737--744},
  year={2020},
  organization={IEEE}
}

@article{mann2007perceptual,
  title={Perceptual-cognitive expertise in sport: A meta-analysis},
  author={Mann, Derek TY and Williams, A Mark and Ward, Paul and Janelle, Christopher M},
  journal={Journal of Sport and Exercise Psychology},
  volume={29},
  number={4},
  pages={457--478},
  year={2007},
  publisher={Human Kinetics, Inc.}
}

@article{salmoni1984knowledge,
  title={Knowledge of results and motor learning: a review and critical reappraisal.},
  author={Salmoni, Alan W and Schmidt, Richard A and Walter, Charles B},
  journal={Psychological bulletin},
  volume={95},
  number={3},
  pages={355--386},
  year={1984},
  publisher={American Psychological Association}
}

@inproceedings{oulasvirta2022computational,
  title={Computational rationality as a theory of interaction},
  author={Oulasvirta, Antti and Jokinen, Jussi PP and Howes, Andrew},
  booktitle={Proceedings of the 2022 CHI Conference on Human Factors in Computing Systems},
  pages={1--14},
  year={2022}
}

@article{fischer2021reinforcement,
  title={Reinforcement learning control of a biomechanical model of the upper extremity},
  author={Fischer, Florian and Bachinski, Miroslav and Klar, Markus and Fleig, Arthur and M{\"u}ller, J{\"o}rg},
  journal={Scientific Reports},
  volume={11},
  number={1},
  pages={14445},
  year={2021},
  publisher={Nature Publishing Group UK London}
}

@article{gwet2008computing,
  title={Computing inter-rater reliability and its variance in the presence of high agreement},
  author={Gwet, Kilem Li},
  journal={British Journal of Mathematical and Statistical Psychology},
  volume={61},
  number={1},
  pages={29--48},
  year={2008},
  publisher={Wiley Online Library}
}

@article{feinstein1990high,
  author  = {Feinstein, Alvan R. and Cicchetti, Domenic V.},
  title   = {High agreement but low kappa: {I}. {T}he problems of two paradoxes},
  journal = {Journal of Clinical Epidemiology},
  volume  = {43},
  number  = {6},
  pages   = {543--549},
  year    = {1990}
}

@article{byrt1993bias,
  author  = {Byrt, Ted and Bishop, Janet and Carlin, John B.},
  title   = {Bias, prevalence and kappa},
  journal = {Journal of Clinical Epidemiology},
  volume  = {46},
  number  = {5},
  pages   = {423--429},
  year    = {1993}
}

\appendix
\section{Robot Training and Policy Reproducibility}
\label{app:implementation}

This appendix records implementation details needed to reproduce the robot probe without repeating the conceptual analysis in \S\ref{sec:robot-probe}. All values are taken from the frozen task configuration used for the six qualified policies.

\subsection{Simulation, Actuation, and Policy Interface}

\textbf{Simulation and body.}
We implement the task in Isaac~Sim~5.1 with Isaac~Lab and the PhysX rigid-body solver. Physics is stepped at $200$\,Hz with control decimation $4$, giving a $50$\,Hz policy rate. Episodes last $15$\,s ($750$ control steps), gravity is $9.81\,\mathrm{m/s^2}$ along $-z$, and training uses $256$ parallel environments. The embodiment is a Unitree G1 humanoid with a free floating base. Non-controlled joints are held near their default configuration by stiff implicit PD control.

\textbf{Action.}
The policy outputs residual joint-position targets about a neutral pose,
\begin{equation}
q^{\mathrm{target}} = q_0 + s \odot \operatorname{clip}(a,-1,1),
\label{eq:action}
\end{equation}
for shoulder pitch, shoulder roll, shoulder yaw, elbow, and wrist pitch. The scales are $s=(0.20,0.20,0.20,0.35,0.00)$\,rad. Thus the wrist-pitch slot is inactive and four joints carry command authority. No action smoothing is applied.

\textbf{Paddle and ball.}
The physical paddle is a $0.015\times0.16\times0.16$\,m plate of mass $0.05$\,kg rigidly welded to the right palm; rendered racket geometry is decorative and does not participate in contact. The ball has radius $0.02$\,m and mass $2.7\times10^{-3}$\,kg. Ball and paddle restitution are $0.9$ and $1.0$, respectively, with average material combination, giving a realized pair restitution of $0.95$. Static/dynamic friction is $0.2/0.1$ for both materials. Domain randomization is disabled for the analyzed policies.

\textbf{Observation.}
The shaped recipe uses a $42$-dimensional observation: controlled-joint position and velocity; projected gravity and base height; palm and paddle position; paddle linear velocity; ball position and velocity; ball position relative to the paddle; previous action; and a five-dimensional cyclic-phase block consisting of ball-phase sine/cosine, relative-phase sine/cosine, and a binary rising-and-decelerating flag. The minimal-bias recipe removes this cyclic-phase block, yielding $37$ dimensions. No frame stacking, recurrent state, or asymmetric privileged critic input is used.

\begin{table}[!htbp]
  \centering
  \small\sffamily
  \renewcommand{\arraystretch}{1.10}
  \setlength{\tabcolsep}{2pt}
  \caption{PPO settings used for all six policies.}
  \label{tab:ppo}
  \setlength{\arrayrulewidth}{0.3pt}
  \arrayrulecolor{black!20}
  \begin{tabular}{|>{\centering\arraybackslash}m{0.53\dimexpr\linewidth-4\tabcolsep-3\arrayrulewidth\relax}|>{\centering\arraybackslash}m{0.47\dimexpr\linewidth-4\tabcolsep-3\arrayrulewidth\relax}|}
  \hline
  \textbf{Hyperparameter} & \textbf{Value} \\
  \hline
  Actor / critic MLP & $[128,128,64]$, ELU \\
  \cline{1-2}
  Initial action noise std. & $0.35$ \\
  \cline{1-2}
  Discount $\gamma$ / GAE $\lambda$ & $0.99$ / $0.95$ \\
  \cline{1-2}
  PPO clip range & $0.2$ \\
  \cline{1-2}
  Value / entropy coefficient & $1.0$ / $0.001$ \\
  \cline{1-2}
  Epochs / minibatches & $5$ / $4$ \\
  \cline{1-2}
  Steps per env. / environments & $24$ / $256$ \\
  \cline{1-2}
  Learning rate & $10^{-3}$, adaptive; target KL $0.01$ \\
  \cline{1-2}
  Maximum gradient norm & $1.0$ \\
  \cline{1-2}
  Training budget / checkpoint interval & $24{,}000$ / $250$ iterations \\
  \hline
  \end{tabular}
\end{table}

\subsection{Reward Specification and Minimal-Bias Audit}
\label{app:reward}

Both recipes optimize the same task-level objective for sustaining valid paddle--ball cycles. The core reward contains contact and rebound outcome terms, rally-continuation terms, and feasibility penalties for falls, ball loss, workspace escape, and excessive action magnitude or rate. Anti-exploitation penalties suppress carrying and sustained-contact dribbling. The shaped recipe additionally contains the eight strike-manner terms in Table~\ref{tab:style-terms}; the minimal-bias recipe sets all eight to zero and removes the engineered cyclic-phase observation block.

\begin{table}[!htbp]
  \centering
  \small\sffamily
  \renewcommand{\arraystretch}{1.10}
  \setlength{\tabcolsep}{2pt}
  \caption{Strike-manner terms removed in the minimal-bias recipe.}
  \label{tab:style-terms}
  \setlength{\arrayrulewidth}{0.3pt}
  \arrayrulecolor{black!20}
  \begin{tabular}{|>{\centering\arraybackslash}m{0.31\dimexpr\linewidth-6\tabcolsep-4\arrayrulewidth\relax}|>{\centering\arraybackslash}m{0.55\dimexpr\linewidth-6\tabcolsep-4\arrayrulewidth\relax}|>{\centering\arraybackslash}m{0.14\dimexpr\linewidth-6\tabcolsep-4\arrayrulewidth\relax}|}
  \hline
  \textbf{Term} & \textbf{Defined on} & \textbf{Weight} \\
  \hline
  Upward strike & Paddle vertical velocity at strike gate & $10.0$ \\
  \cline{1-3}
  Impact strike energy & Normal-relative closing speed at contact & $4.0$ \\
  \cline{1-3}
  Contact up-strike & Signed paddle vertical velocity at contact & $4.0$ \\
  \cline{1-3}
  Phase impact & Rising-and-decelerating flag at valid bounce & $6.0$ \\
  \cline{1-3}
  Phase lock & Cycle-to-cycle relative-phase consistency & $6.0$ \\
  \cline{1-3}
  Release chase & Chasing the ball after release & $8.0$ \\
  \cline{1-3}
  Drive-through retraction & Early paddle retraction & $8.0$ \\
  \cline{1-3}
  Plate levelness & Squared vertical component of paddle normal & $2.0$ \\
  \hline
  \end{tabular}
\end{table}

Among the eight RQ1 candidate variables, the shaped recipe references paddle normal velocity, paddle deceleration, paddle levelness, horizontal contact offset, and relative phase. Contact height and incoming ball vertical velocity are not reward arguments. In the minimal-bias recipe, horizontal contact offset is the only candidate still referenced by a core task reward. Thus, the minimal-bias recipe is not reward-free; it specifically removes movement-specific incentives and engineered phase observations while preserving the task objective required to learn sustained bouncing.

\subsection{Frozen Qualification Procedure}
\label{app:qualification}

Policy qualification is performed before candidate-variable inspection. A valid cycle requires separation from the paddle, free flight, a subsequent apex, and a descending return without fall or workspace escape. The recoverable rise band is $0.10$--$0.40$\,m. Screening, qualification, and final evaluation use disjoint seeds.

\begin{table}[!htbp]
  \centering
  \small\sffamily
  \renewcommand{\arraystretch}{1.10}
  \setlength{\tabcolsep}{2pt}
  \caption{Frozen qualification gates and the held-out range observed across the six qualified policies. Confidence-bound directions follow the criterion: lower bounds for proportions and survival, upper bounds for return-map contraction.}
  \label{tab:qualification-gates}
  \setlength{\arrayrulewidth}{0.3pt}
  \arrayrulecolor{black!20}
  \begin{tabular}{|>{\centering\arraybackslash}m{0.35\dimexpr\linewidth-6\tabcolsep-4\arrayrulewidth\relax}|>{\centering\arraybackslash}m{0.34\dimexpr\linewidth-6\tabcolsep-4\arrayrulewidth\relax}|>{\centering\arraybackslash}m{0.31\dimexpr\linewidth-6\tabcolsep-4\arrayrulewidth\relax}|}
  \hline
  \textbf{Criterion} & \textbf{Required value} & \textbf{Held-out observed range} \\
  \hline
  Valid-bounce proportion & $95\%$ CI lower bound $\geq0.75$ & $0.942$--$0.996$ \\
  \cline{1-3}
  Proportion in recoverable/\allowbreak target rise band & $95\%$ CI lower bound $\geq0.30$ & $0.851$--$0.981$ \\
  \cline{1-3}
  Rally survival to evaluation horizon & $95\%$ CI lower bound $\geq0.60$ & $0.832$--$0.981$ \\
  \cline{1-3}
  Cycle-rise return-map slope & $|\lambda|<1$ point and by CI & $|\lambda|=0.042$--$0.623$ \\
  \cline{1-3}
  2-D return-map spectral radius & upper $95\%$ bound $<1$ & $\rho=0.068$--$0.630$ \\
  \cline{1-3}
  Fall rate & $0$ & $0$ for all policies \\
  \hline
  \end{tabular}
\end{table}

Proportion estimates use episode-clustered percentile bootstrap intervals with $2{,}000$ replicates. Rally survival is summarized by Kaplan--Meier survival~\cite{kaplan1958nonparametric} with restricted mean survival time~\cite{royston2013restricted}. Return-map intervals are obtained by episode-clustered bootstrap over consecutive valid-cycle pairs. All three shaped policies (S101--S103) and all three minimal-bias policies (U201--U203) pass every gate and enter the candidate analysis.

\section{Candidate Prioritization and Control Diagnostics}
\label{app:regulation-analysis}

This appendix specifies the estimators and aggregation rule used for the six policies in \S\ref{subsec:regulated-relations}.

\textbf{Standardization and outcome model.}
Within each policy, we retain valid cycles with complete candidate and outcome data. We standardize each candidate using its mean and population standard deviation over these cycles; a standard deviation at or below $10^{-12}$ is replaced by one. Let $x_k\in\mathbb{R}^{8}$ denote the standardized state and $A_k$ the following absolute apex. The implementation first subtracts the median valid-cycle apex, then centers and scales the outcome, equivalently giving $y_k=(A_k-\bar A)/s_A$. We fit
\begin{equation}
    \hat J^{\top}=\arg\min_{\beta}
    \sum_{k=1}^{N}(y_k-\beta^{\top}x_k)^2
    +\lambda_J\lVert\beta\rVert_2^2,
    \qquad \lambda_J=1.0.
    \label{eq:ridge-jacobian}
\end{equation}
Thus, $\hat J$ relates standardized candidate deviations to standardized apex deviations. We evaluate prediction by leaving out whole episodes and recomputing standardization within each training fold. Held-out-episode $R^2$ ranges from $.133$ to $.552$. This evaluates predictive association within the observed policies, not causal identification or transfer to human performers.

\textbf{UCM projection.}
With $u=\hat J^{\top}/\lVert\hat J\rVert$, the outcome-sensitive and outcome-preserving projectors are
\begin{equation}
    P_{\perp}=uu^{\top},\qquad P_{\mathrm{UCM}}=I-uu^{\top}.
    \label{eq:ucm-projectors}
\end{equation}
For $d=8$, their global variances are
\begin{equation}
    V_{\perp}=\frac{1}{N}\sum_k\lVert P_{\perp}x_k\rVert^2,
    \qquad
    V_{\mathrm{UCM}}=\frac{1}{(d-1)N}\sum_k\lVert P_{\mathrm{UCM}}x_k\rVert^2.
    \label{eq:ucm-global-variance}
\end{equation}
For coordinate vector $e_i$, the candidate-level variances are
\begin{equation}
\begin{aligned}
    V_{\perp}^{(i)}=\frac{1}{N}\sum_k(e_i^{\top}P_{\perp}x_k)^2,\qquad
    V_{\mathrm{UCM}}^{(i)}=\frac{1}{N}\sum_k(e_i^{\top}P_{\mathrm{UCM}}x_k)^2.
\end{aligned}
\label{eq:ucm-per-dimension}
\end{equation}
The implementation floors each variance before taking the natural-log ratio:
\begin{equation}
    R_i=\log\frac{\max(V_{\mathrm{UCM}}^{(i)},\varepsilon)}
                       {\max(V_{\perp}^{(i)},\varepsilon)},
    \qquad \varepsilon=10^{-9}.
    \label{eq:ucm-ratio-app}
\end{equation}
Larger $R_i$ indicates more variation in the local outcome-preserving subspace. The primary ranking uses normalized squared outcome loading (Eq.~\ref{eq:primary-loading}); $-R_i$ is an alternative variance-organization standard. Because both derive from the same fitted association vector, they are not independent evidence.

\textbf{Signed feedback gain.}
The feedback estimator uses per-control-step changes within episodes, rather than candidate-level cycle return slopes. Let $\Delta q_t$ and $\Delta a_t$ denote changes in candidate features and policy actions, each scaled by its pooled within-episode difference standard deviation. Two ridge models, both with penalty $1.0$, estimate
\begin{equation}
    \Delta a_t=B_m^{\top}\Delta q_t+\xi_t,
    \qquad
    \Delta q_{t+1}=B_h^{\top}\Delta a_t+\zeta_t.
\end{equation}
For row $i$ of $B_m$, written as column vector $m_i$, and column $i$ of $B_h$, denoted $h_i$, we compute
\begin{equation}
    K_i^{\mathrm{signed}}=-\frac{m_i^{\top}h_i}{\lVert h_i\rVert}.
    \label{eq:restoration-app}
\end{equation}
Positive values indicate that the fitted action response opposes an increase in the candidate; negative values indicate reinforcement. The gain is unavailable when $\lVert h_i\rVert\leq10^{-9}$. To avoid circular interpretation for command-coupled variables, signed gains are supplementary diagnostics for relative phase, contact height, horizontal contact offset, and incoming ball vertical velocity; they do not enter the common ranking. These gains describe fitted closed-loop associations, not an experimentally identified causal effect.

\textbf{Cycle contraction.}
Using consecutive cycles within episodes for which both cycles are valid, we fit an apex return slope $a_A$ around the median valid-cycle apex and a joint apex--relative-phase return matrix $M$. The scalar fit requires at least three pairs and a nonzero predictor sum of squares; the joint fit requires at least five pairs and finite phase values. Relative phase is centered and wrapped to $(-\pi,\pi]$. We assign $C_i=1-|a_A|$ to contact height and incoming ball vertical velocity, and $C_i=1-\rho(M)$ to impact phase and relative phase, where $\rho(M)$ is the spectral radius. The contraction term is unavailable for other candidates or when the corresponding fit is unavailable. These are shared return-map summaries, not separate return slopes for each candidate.

\textbf{Common ranking and sensitivity.}
All eight candidates receive the same primary statistic, $L_i$ in Eq.~\ref{eq:primary-loading}. We do not round scores before ranking. Cross-policy priority uses the top-three-in-four-of-six screen with one minimal-bias policy. Appendix~\ref{app:common-c1-proposal} reports pointwise episode-bootstrap intervals, alternative metrics and separate aggregation sensitivity.

\section{Common-Standard Candidate Prioritization}
\label{app:common-c1-proposal}
We evaluate the eight candidate variables using a common outcome-association statistic. With standardized predictors and next-apex outcome, ridge regression with penalty 1 gives coefficients $\hat b_i$ and normalized loading $L_i=\hat b_i^2/\sum_j\hat b_j^2$. This statistic measures local multivariate association in the observed closed-loop traces; it does not identify active regulation, and a low rank does not show that a candidate is irrelevant. Absolute coefficient magnitude has the same ordering and is not independent corroboration.
We summarize replication as top-three loading in at least four of six policies, including at least one minimal-bias policy. Two thousand episode-cluster resamples per fixed policy refit standardization and regression. Confidence intervals are pointwise percentile intervals; bootstrap retention is a stability summary, not a posterior probability. Empty/invalid-cycle episodes remain eligible clusters.

\begin{table}[!htbp]
\centering\small\sffamily
\renewcommand{\arraystretch}{1.12}
\setlength{\tabcolsep}{3pt}
\setlength{\arrayrulewidth}{0.3pt}
\arrayrulecolor{black!20}
\caption{Primary ranks and the percentage of resamples meeting the cross-policy screen. The policy-informed VLMs received screen counts and rounded selection rates.}
\label{tab:common-c1-primary}
\resizebox{\linewidth}{!}{%
\begin{tabular}{|c|c|c|c|c|c|c|c|}
\hline
\textbf{Candidate} & \textbf{S101} & \textbf{S102} & \textbf{S103} & \textbf{U201} & \textbf{U202} & \textbf{U203} & \textbf{Retention} \\
\hline
Impact phase & 2 & 8 & 5 & 3 & 2 & 6 & 6.00\% \\ \hline
Relative phase & 5 & 2 & 6 & 5 & 5 & 8 & 0.30\% \\ \hline
Paddle deceleration & 1 & 1 & 3 & 2 & 7 & 1 & 98.90\% \\ \hline
Contact height & 6 & 6 & 8 & 4 & 3 & 4 & 0.55\% \\ \hline
Contact offset & 7 & 4 & 7 & 7 & 6 & 7 & 0.00\% \\ \hline
Paddle normal velocity & 3 & 3 & 2 & 8 & 4 & 3 & 45.45\% \\ \hline
Paddle levelness & 8 & 7 & 4 & 6 & 8 & 5 & 0.00\% \\ \hline
Incoming vertical velocity & 4 & 5 & 1 & 1 & 1 & 2 & 93.70\% \\ \hline
\end{tabular}%
}
\end{table}

Deceleration is stable under this standard; normal velocity meets the point rule but is uncertain under episode resampling. Incoming ball velocity is outcome-associated without thereby establishing active regulation. Impact phase reaches the top three in three policies but rarely passes the screen under resampling (6.00\%). Low levelness loading does not establish that orientation can never matter.

\textbf{Sensitivity to the metric.}
To compare two common metrics, we also ranked all eight candidates by within-policy standardized $-R_i$. This changed only two pairs: in S102, impact phase and levelness exchanged ranks 8 and 7, and in U203, deceleration and incoming velocity exchanged ranks 1 and 2. All six top-three sets were preserved. Selection rates under the variance criterion were 97.20\% for deceleration, 47.20\% for normal velocity and 95.15\% for incoming velocity. Both criteria use the fitted outcome direction. Absolute marginal correlation also retained these three candidates, with median within-policy Kendall $\tau_b=0.464$ relative to loading. Ranking by the cycle-persistence diagnostic $\kappa_i$ selected contact offset and incoming velocity, illustrating the consequence of changing the target from outcome association to temporal persistence.

\textbf{Sensitivity to the aggregation rule.}
With loading fixed, requiring a top-two rank in at least four policies, including one minimal-bias policy, retained deceleration and incoming velocity. Each qualified in four policies. Normal velocity qualified in one. Thus its priority depends both on which episodes are sampled and on the chosen cutoff. The resampling holds the six trained policies fixed.

\textbf{Control diagnostics.}
Table~\ref{tab:c1-control-profiles} reports eligible signed gains and both return maps. The variance ratio is defined in Eq.~\ref{eq:per-dim-ucm-score}; its alternative order is reported above. Relative phase had positive point estimates of the signed gain in all six policies and a top-three outcome loading in only one. Conversely, deceleration ranked highly despite having no interpretable signed gain. These diagnostics answer different questions. For a separate measure of cycle persistence we fit consecutive valid cycles within episodes,
\begin{equation}
  \delta x_{k+1}^{(i)}=(1-\kappa_i)\delta x_k^{(i)}+\eta_k .
  \label{eq:restoration-main}
\end{equation}
Deviations are centered on the policy mean, with circular centering and wrapping for phases. The slope $1-\kappa_i$ quantifies linear carry-over. Independent cycles can yield $\kappa_i\approx1$ without active correction. This coefficient is distinct from the signed action response and the shared return-map contraction.
\begin{table}[!htbp]
\centering\small\sffamily
\renewcommand{\arraystretch}{1.12}
\setlength{\tabcolsep}{3pt}
\setlength{\arrayrulewidth}{0.3pt}
\arrayrulecolor{black!20}
\caption{Signed gains and shared return-map contractions across the six policies. Only the four candidates that involve the ball have signed gains. Each return-map row reports one fitted system quantity per policy.}
\label{tab:c1-control-profiles}
\resizebox{\linewidth}{!}{%
\begin{tabular}{|c|c|c|c|c|c|c|}
\hline
\textbf{Diagnostic} & \textbf{S101} & \textbf{S102} & \textbf{S103} & \textbf{U201} & \textbf{U202} & \textbf{U203} \\
\hline
\multicolumn{7}{c}{\textbf{Signed state--action gain}} \\ \hline
Relative phase & 0.114 & 0.003 & 0.009 & 0.132 & 0.102 & 0.067 \\ \hline
Contact height & 0.052 & -0.046 & -0.017 & -0.107 & -0.058 & -0.028 \\ \hline
Contact offset & -0.609 & -0.379 & -0.332 & -0.015 & -0.546 & -0.001 \\ \hline
Incoming vertical ball velocity & -0.139 & -0.233 & -0.207 & -0.099 & -0.153 & -0.130 \\ \hline
\multicolumn{7}{c}{\textbf{Return-map contraction}} \\ \hline
Apex & 0.289 & 0.331 & 0.995 & 0.529 & 0.388 & 0.332 \\ \hline
Apex and relative phase & 0.288 & 0.323 & 0.364 & 0.534 & 0.387 & 0.321 \\ \hline
\end{tabular}%
}
\end{table}

\begin{table}[!htbp]
\centering\small\sffamily
\renewcommand{\arraystretch}{1.12}
\setlength{\tabcolsep}{2pt}
\setlength{\arrayrulewidth}{0.3pt}
\arrayrulecolor{black!20}
\caption{Per-policy loadings and pointwise 95\% episode-bootstrap intervals.}
\resizebox{\linewidth}{!}{%
\begin{tabular}{|c|c|c|c|c|c|c|}
\hline
\textbf{Candidate} & \textbf{Policy} & \textbf{Loading} & \textbf{95\% CI} & \textbf{Policy} & \textbf{Loading} & \textbf{95\% CI} \\ \hline
\multirow{3}{*}{\shortstack[c]{Impact phase}} & S101 & 0.2035 & [0.0583, 0.3824] & U201 & 0.1679 & [0.0292, 0.2907] \\ \cline{2-7}
 & S102 & 0.0064 & [0.0000, 0.1196] & U202 & 0.1020 & [0.0408, 0.1838] \\ \cline{2-7}
 & S103 & 0.0514 & [0.0085, 0.1194] & U203 & 0.0278 & [0.0022, 0.0887] \\ \hline
\multirow{3}{*}{\shortstack[c]{Relative phase}} & S101 & 0.0817 & [0.0019, 0.2427] & U201 & 0.0646 & [0.0040, 0.1602] \\ \cline{2-7}
 & S102 & 0.1832 & [0.0094, 0.3688] & U202 & 0.0189 & [0.0005, 0.0643] \\ \cline{2-7}
 & S103 & 0.0244 & [0.0008, 0.0874] & U203 & 0.0000 & [0.0000, 0.0252] \\ \hline
\multirow{3}{*}{\shortstack[c]{Paddle\\deceleration}} & S101 & 0.4671 & [0.2427, 0.5616] & U201 & 0.1998 & [0.0274, 0.4267] \\ \cline{2-7}
 & S102 & 0.6525 & [0.2817, 0.8567] & U202 & 0.0074 & [0.0000, 0.0303] \\ \cline{2-7}
 & S103 & 0.2042 & [0.1105, 0.2844] & U203 & 0.3185 & [0.0314, 0.4691] \\ \hline
\multirow{3}{*}{\shortstack[c]{Contact height}} & S101 & 0.0254 & [0.0001, 0.1595] & U201 & 0.0934 & [0.0053, 0.2062] \\ \cline{2-7}
 & S102 & 0.0107 & [0.0000, 0.0911] & U202 & 0.0337 & [0.0017, 0.1157] \\ \cline{2-7}
 & S103 & 0.0049 & [0.0000, 0.0247] & U203 & 0.0976 & [0.0112, 0.1652] \\ \hline
\multirow{3}{*}{\shortstack[c]{Contact offset}} & S101 & 0.0053 & [0.0000, 0.0263] & U201 & 0.0053 & [0.0000, 0.0601] \\ \cline{2-7}
 & S102 & 0.0423 & [0.0108, 0.0848] & U202 & 0.0141 & [0.0057, 0.0280] \\ \cline{2-7}
 & S103 & 0.0136 & [0.0059, 0.0282] & U203 & 0.0234 & [0.0015, 0.1358] \\ \hline
\multirow{3}{*}{\shortstack[c]{Paddle normal\\velocity}} & S101 & 0.1108 & [0.0009, 0.3472] & U201 & 0.0002 & [0.0001, 0.2993] \\ \cline{2-7}
 & S102 & 0.0869 & [0.0012, 0.3298] & U202 & 0.0270 & [0.0028, 0.0831] \\ \cline{2-7}
 & S103 & 0.2921 & [0.1419, 0.4106] & U203 & 0.1801 & [0.0002, 0.3231] \\ \hline
\multirow{3}{*}{\shortstack[c]{Paddle levelness}} & S101 & 0.0017 & [0.0000, 0.1189] & U201 & 0.0292 & [0.0002, 0.1153] \\ \cline{2-7}
 & S102 & 0.0065 & [0.0000, 0.0867] & U202 & 0.0005 & [0.0000, 0.0140] \\ \cline{2-7}
 & S103 & 0.0804 & [0.0298, 0.1410] & U203 & 0.0418 & [0.0002, 0.0964] \\ \hline
\multirow{3}{*}{\shortstack[c]{Incoming\\vertical velocity}} & S101 & 0.1045 & [0.0405, 0.1639] & U201 & 0.4396 & [0.2319, 0.5933] \\ \cline{2-7}
 & S102 & 0.0114 & [0.0000, 0.0903] & U202 & 0.7964 & [0.6338, 0.8742] \\ \cline{2-7}
 & S103 & 0.3290 & [0.1690, 0.5613] & U203 & 0.3109 & [0.0781, 0.8085] \\ \hline
\end{tabular}%
}
\end{table}

\section{Exploratory Proficiency Analysis}
\label{app:proficiency}
The primary continuous predictor is the mean of three pre-study bounce counts, standardized across the 32 observers. Models include condition and pair fixed effects; 95\% intervals use participant-clustered standard errors and a $t_{31}$ reference. Completeness and supported-response yield use all 256 responses; conditional support uses the 239 responses stating a factor and direction. The intervals condition on the author-coded outcomes and do not incorporate coding uncertainty.

\begin{table}[!htbp]
\centering\small\sffamily
\renewcommand{\arraystretch}{1.12}
\setlength{\tabcolsep}{5pt}
\setlength{\arrayrulewidth}{0.3pt}
\arrayrulecolor{black!20}
\caption{Exploratory associations per SD of baseline proficiency (percentage points).}
\resizebox{\linewidth}{!}{%
\begin{tabular}{|c|c|c|c|}
\hline
\textbf{Outcome} & \textbf{Estimate} & \textbf{95\% CI} & \textbf{Responses} \\
\hline
complete & 1.12 & [-4.88, 7.11] & 256 \\ \hline
supported & -2.34 & [-8.20, 3.53] & 256 \\ \hline
supported assessable & -1.17 & [-7.62, 5.28] & 239 \\ \hline
\end{tabular}%
}
\end{table}

Sensitivity uses log(1+mean count), role coverage, and a condition-by-proficiency interaction. Interactions are not fit for role outcomes with no variation in one condition; such ceilings do not identify a proficiency gradient. The completeness interaction estimate is $-8.87$ pp ($[-20.54,2.81]$, unstructured relative to structured). Endpoints and interactions are exploratory, without multiplicity-adjusted discovery claims. The observed eight pairs and 32 participants limit precision and generalization.

\section{Explanation Coding}
\label{app:coding-protocol}
Coding uses the primary proposition or a connected causal chain in each response. Factor, direction, temporal anchor and outcome relation are each classified as valid, absent or unclear/role-mismatched, and coherence is assessed separately. Completeness requires four valid roles in one coherent explanation. Ambiguous expressions are retained as unclear, and roles from unrelated claims are not combined to create a complete account. The first author coded all responses under written coding instructions, and all reported analyses use these labels.

To assess the consistency of role coding, a second coauthor independently coded a balanced sample of 56 responses, selected with a fixed seed before labels or evaluation outcomes were consulted: 16 human responses per format and four VLM responses per source-by-format cell. The sample includes one response from each observer, every model in each VLM cell, and balanced representation of the eight performance pairs. Responses were presented in shuffled order with the same written instructions, and source, format, model, first-author judgments and aggregate results were withheld.

Agreement is computed on the binary validity of each role from judgments made before any discussion (Table~\ref{tab:icr}). Valid was the majority label for every role under both coders (62.5\% to 94.6\% of each coder's judgments), so expected chance agreement is high and Cohen's $\kappa$ can remain low even when observed agreement is high~\cite{feinstein1990high,byrt1993bias}. Gwet's AC1 is less affected by such prevalence and is therefore the more appropriate summary here~\cite{gwet2008computing}; we report $\kappa$ alongside it for completeness. Disagreements were largely one-directional: in 41 of the 43 factor, direction and outcome-relation disagreements, the coauthor judged not valid a role that the first author judged valid, consistent with a stricter validity threshold rather than a different reading of the role definitions. For temporal anchors, the two coders judged nearly the same number of responses valid (41 and 40 of 56). Under the coauthor's labels, structured human responses were likewise more often complete (7/16 versus 1/16; two-sided Fisher exact $p=.037$) and temporally anchored (13/16 versus 5/16; $p=.011$) than unstructured responses, consistent with the main analysis.

\begin{table}[!htbp]
\centering\small\sffamily
\renewcommand{\arraystretch}{1}
\setlength{\tabcolsep}{2pt}
\setlength{\arrayrulewidth}{0.3pt}
\arrayrulecolor{black!20}
\caption{Agreement between the first author and an independent coauthor on the validity of each explanation role in 56 sampled responses.}
\label{tab:icr}
\begin{tabular}{!{\color{black!20}\vrule width \arrayrulewidth}
>{\centering\arraybackslash}m{0.30\linewidth}
!{\color{black!20}\vrule width \arrayrulewidth}
>{\centering\arraybackslash}m{0.18\linewidth}
!{\color{black!20}\vrule width \arrayrulewidth}
>{\centering\arraybackslash}m{0.16\linewidth}
!{\color{black!20}\vrule width \arrayrulewidth}
>{\centering\arraybackslash}m{0.18\linewidth}
!{\color{black!20}\vrule width \arrayrulewidth}}
\hline
\textbf{Role} & \textbf{Agreement} & \textbf{Cohen's $\boldsymbol{\kappa}$} & \textbf{Gwet's AC1} \\
\hline
Factor & 69.6\% & 0.23 & 0.54 \\ \hline
Direction & 69.6\% & 0.23 & 0.52 \\ \hline
Temporal anchor & 66.1\% & 0.15 & 0.43 \\ \hline
Outcome relation & 83.9\% & 0.34 & 0.79 \\ \hline
\end{tabular}\end{table}

Observational cue, direction, timing, and outcome are compared against the corresponding recordings and reconstructed measurements. Response-level alignment requires agreement on cue and direction; timing and outcome are reported separately. A role that is not stated differs from a stated claim with insufficient observational evidence.

\section{Simulation Calibration and Sensitivity}
\label{app:intervention-uncertainty}
\textbf{Impact model and held-out prediction.}
The fitted effective normal coefficient is 0.7506503 and the tangential gain is 0.1805100. These parameterize translational impact response rather than identifying rubber friction or latent spin. Fitting uses 994 observed rebounds from five performers. The evaluation uses 1,236 rebounds from five other performers; it is conditional on an observed rebound rather than a prospective contact/miss prediction. Outgoing-velocity vector error has median 0.258\,m/s, 90th percentile 0.474\,m/s and RMSE 0.312\,m/s. A 2,000-draw performer-cluster bootstrap gives the 95\% RMSE interval $[0.219,0.386]$\,m/s.

\textbf{Reference interventions and parameter sensitivity.}
The sensitivity reference set contains 30 distinct direct physical specifications, with the tracked source trajectory, factor, direction, dose, event or interval, outcome and tolerance fixed. Nominal replays agree within half the endpoint-specific tolerance: 16 are supportive, 13 show no detectable effect and one opposes the prediction. Five leave-one-fitting-performer parameter fits preserve every nominal verdict across 150 paired comparisons. This tests fitting-sample variation within the chosen impact law, separately from reconstruction error or model discrepancy.

\textbf{Reconstruction perturbations.}
One-at-a-time paired probes apply positive and negative changes in five quantities: the recorded local initial-ball fit RMS in vertical position; that RMS divided by seven recorded frame intervals in vertical velocity; 1\,mm of paddle vertical displacement; one degree of paddle rotation; and one recorded frame of paddle timing (approximately 8.34\,ms). The ball scales use measured residuals, whereas the paddle and timing scales are explicit sensitivity assumptions. Timing shifts the source-motion clock while preserving the intervention interval and target; the same perturbation applies to the paired baseline and counterfactual. These are finite sensitivity scenarios, not calibrated confidence intervals or a joint reconstruction-error distribution.

Of 300 scenarios, 297 satisfy the validity and realization checks: 151 supportive, 138 without detectable effect and eight opposing. Three timing probes fail factor realization and are excluded from those effect counts. Twenty-three specifications retain their nominal verdict under all ten probes, and eleven are supportive throughout. Verdicts changed in 11 of the 297 eligible scenarios; seven of these followed a one-frame shift in paddle timing, and every other perturbation changed at most one verdict. Repeated scenarios are sensitivity checks on the same specifications, not independent explanation-level observations. The results do not establish stability of the full 66-response VLM set, mapped proxies, recurrent extensions or untested perturbation combinations.

\textbf{Intervention specifications and aggregation.}
The 66 eligible VLM explanations are operationalized through 81 recorded interpretations: 51 explanations concern a local event and 15 a displayed interval. Each of the 130 eligible human explanations is operationalized through one recorded interpretation with a single stated endpoint. Each interpretation identifies the source side, event or interval, edited quantity, corrective and opposite directions, nominal dose, outcome components and endpoint tolerances. We use 1 and 0.5\,ms solver steps to check numerical consistency. Incoming vertical ball velocity is varied by $\pm15\%$ of its descending baseline velocity one source-video frame before the reference contact, preserving position, horizontal velocity and earlier flight. Requested and realized changes are stored separately. Direct edits, kinematic mappings and exploratory proxies retain their respective evidence scope. Support for a local component, such as apex height, indicates a detectable modeled difference rather than full task success.

\textbf{Response-level aggregation.}
The directional-effect criterion is common to the evaluated comparisons, and one aggregation rule applies to every human and VLM explanation, irrespective of source, information package or format. A response is supportive when at least one prespecified outcome component under at least one recorded interpretation changes beyond its tolerance in the predicted direction. It is unsupportive when it has evaluable components and none changes in the predicted direction, and limited when no component can be evaluated or the baseline does not reproduce the source opportunity. For a human explanation, with one interpretation and one stated endpoint, this rule reduces to the stated consequence. Support for one component indicates a modeled local consequence rather than validation of the entire explanation. Semantic mappings are exploratory; their uncertainty is separate from the physical perturbations above.

\end{document}